\documentclass[aps,amsmath,amssymb,twocolumn,nofootinbib]{revtex4}

\usepackage{amsmath,amssymb,amsthm,bm,mathtools,mathrsfs,microtype,graphicx,ulem,xcolor}

\usepackage{tikz}
\usetikzlibrary{arrows.meta,positioning,calc}
\usepackage{pgfplots}
\pgfplotsset{compat=1.18}
\usepackage{xcolor}
\usepgfplotslibrary{groupplots}
\usepackage{capt-of}
\usepackage[hypertexnames=false]{hyperref}

\begin{document}

\title{General theory and precision limits
of quasi-Hermitian quantum sensors}
\author{Aritra Ghosh\footnote{aritraghosh500@gmail.com}}
\affiliation{Center for Theoretical Physics, Polish Academy of Sciences, Warsaw, Poland}
\vskip-2.8cm
\date{\today}
\vskip-0.9cm

\vspace{5mm}
\begin{abstract}
Quasi-Hermitian Hamiltonians, which are self-adjoint with respect to a positive-definite metric, have been proposed for quantum sensing. In this work, we show that two laboratory realizations compatible with a given quasi-Hermitian Hamiltonian and metric operator can differ in estimation precision because their physical Hamiltonians may respond differently to changes in the unknown parameter being estimated. We demonstrate that the independent knowledge of how a suitable set of fixed laboratory observables is represented by operators in the quasi-Hermitian representation can resolve this ambiguity, instantiating the formalism with nonreciprocal two-level sensors. We then show that the sensitivity of the energy spectrum to the parameter to be estimated sets a lower bound on the optimized quantum Fisher information over laboratory realizations, in agreement with Hermitian Hamiltonian metrology, but no finite upper bound generally exists without further constraints on the laboratory realization. Comparing with Hermitian sensors at equal interrogation time, we find that a Hermitian reference sensor can attain at least the same precision when the local physical signal couples equally strongly in both the sensors.
\end{abstract}
\maketitle

\section{Introduction}
\label{sec_introduction}

Exceptional points (EPs), unique to non-Hermitian systems, have attracted considerable attention for quantum sensing owing to their unusual spectral properties and the possibility of enhancing the response to weak perturbations \cite{Wiersig_2014,Chen_2017,Hodaei_2017}. At an EP, two or more eigenvalues and eigenvectors coalesce and the non-Hermitian operator develops a Jordan structure \cite{Berry_2004,Heiss_2012,Ashida_2020}. However, an enhanced spectral response does not necessarily translate into an improvement in the precision with which an unknown parameter can be estimated \cite{Langbein_2018,Lau_2018,Zhang_2019,Bao_2021,Ding_2023}. For fixed laboratory measurements, estimation precision is ultimately governed by the statistical distinguishability of the physical states generated by the sensor \cite{Braunstein_1994,Paris_2009,Giovannetti_2011}, and recent studies of open-system sensors have established fundamental limitations on EP-induced metrological enhancements
\cite{Wiersig_2026,Ghosh_2026}, although finite improvements in estimation precision still remain feasible. Non-Hermitian sensors with exponentially growing sensitivities have also been proposed \cite{McDonald_2020,Budich_2020}, while their robustness against fluctuations has been examined in \cite{Ehrhardt_2024}.

\vspace{2mm}

An interesting class of non-Hermitian sensors based on quasi-Hermitian and $\mathcal{PT}$-symmetric Hamiltonians has been recently explored theoretically and experimentally \cite{Chu_2020,Yu_2020,Yu_2023,Arkhipov_2026,Naikoo_2026}. It is well known that quasi-Hermitian Hamiltonians, which admit the condition \cite{Scholtz_1992,Bender_2002,Mostafazadeh_2002,Mostafazadeh_2010,Bagarello_2015}
\begin{equation}
H^\dagger\Theta = \Theta H,
\label{quasi_hermiticity}
\end{equation}
admit an entirely real spectrum for $\Theta > 0$; we assume finite-dimensional operators only, in order to avoid operator-domain subtleties \cite{Krejcirik_2015}. The corresponding physical inner product is $\langle\psi|\phi\rangle_\Theta
= \langle\psi|\Theta|\phi\rangle$ and it follows that
\begin{equation}
\frac{d}{dt} \langle\psi|\Theta|\psi\rangle =
i\langle\psi|(H^\dagger\Theta-\Theta H)|\psi\rangle = 0,
\label{norm_conservation}
\end{equation}
where we have assumed that $\Theta$ is time independent and have used the Schr\"odinger equation $i\partial_t|\psi\rangle=H|\psi\rangle$ (we assume $\hbar =1$). Thus, the evolution generated by $H$ is unitary with respect to the physical inner product defined by the metric operator $\Theta$, preserving standard quantum-information principles \cite{Ju_2019}. The positive definiteness of $\Theta$ ensures positive norms and, together with Eq. (\ref{quasi_hermiticity}),
the reality of the spectrum
\cite{Mostafazadeh_2002,Mostafazadeh_2010}. Recently, the authors of \cite{Arkhipov_2026} have developed a covariant formulation of the quantum Fisher information (QFI) for quasi-Hermitian sensors, accounting for the dependence of the physical inner product on the parameter to be estimated. They established the equivalence between the covariant QFI and the conventional QFI of an associated Hermitian system and demonstrated enhanced estimation precision in some non-Hermitian sensing models. In order to examine whether quasi-Hermitian sensors offer fundamental benefits, one must first ask whether the metrological performance is uniquely determined by the Hamiltonian or whether it depends on additional physical information.

\vspace{2mm}

The question posed above is particularly important because it is well known that the metric $\Theta$ associated with a quasi-Hermitian Hamiltonian is generally nonunique
\cite{Scholtz_1992,Mostafazadeh_2006,Musumbu_2007,Mostafazadeh_2008,Geyer_2008,Znojil_2025} and various approaches to resolving this ambiguity have been considered, including the specification of additional physical observables
\cite{Scholtz_1992,Mostafazadeh_2006,Geyer_2008,Znojil_2025} and symmetry-based constructions \cite{Bender_2002,Mostafazadeh_2008}. For quantum sensing, however, the problem extends beyond the determination of the metric at a given value of the unknown parameter. Since the QFI quantifies the distinguishability of states corresponding to neighboring parameter values, a prescription for identifying the corresponding physical Hilbert spaces is also required. The geometric framework for such identifications has been recently developed in terms of metric-compatible connections and covariant derivatives in the parameter space
\cite{Mostafazadeh_2018,Ju_2024,Arkhipov_2026a,Das_2026,Wang_2026} and has been used in the covariant formulation of the QFI in \cite{Arkhipov_2026}. While the unitary freedom of the Dyson map has been recognized in \cite{Arkhipov_2026} and treated as a gauge freedom that can be chosen to be parameter independent, this interpretation presupposes that the transformation is a passive change of representation. One essential question for quantum sensing is what additional physical information is required to distinguish such a passive
change of representation from a change in the physical parameter encoding of the sensor.

\vspace{2mm}

In this work, we develop an operational framework for quasi-Hermitian quantum sensing in which independently identified operators for laboratory measurements and controls provide the information required to determine the metric and the associated parameter-space connection, which may otherwise remain ambiguous. Building on the known results concerning metric nonuniqueness \cite{Scholtz_1992,Mostafazadeh_2006,Musumbu_2007,Mostafazadeh_2008}, as well as the nonuniqueness of Dyson maps \cite{Ghosh_2026a}, we examine what else must be known about the laboratory measurements to determine the estimation precision. Generalizing the two-level nonreciprocal sensors of \cite{Arkhipov_2026}, we demonstrate that distinct laboratory realizations that share a Hamiltonian and an independently determined metric can yield arbitrarily different optimized QFIs due to Dyson-map nonuniqueness, and show how uniqueness can be restored through additional measurements. We then show that for quasi-Hermitian sensors, the spectral response determines a lower bound on the optimized QFI over different laboratory realizations, whereas no finite upper bound generally exists without additional constraints on the physical parameter encoding. Once the laboratory realization is fixed, however, we show that the local physical signal strength determines a finite upper bound on the optimized QFI at any fixed interrogation time and an optimal Hermitian reference sensor matched in that strength attains at least the same precision.

\vspace{2mm}

The paper is organized as follows. In Sec. \ref{sec_quasi_hermitian_sensors}, we review the quasi-Hermitian framework of quantum mechanics \cite{Scholtz_1992,Mostafazadeh_2010}, the covariant QFI \cite{Arkhipov_2026}, and the standard calculation of quantum Fisher information for Hamiltonian parameter estimation
\cite{Braunstein_1994,Pang_2014}. Sec. \ref{sec_metric_calibration} then shows how independently known measurement and control operators can determine the physical metric, while Sec. \ref{sec_operational_qfi} identifies the additional information needed to fix the parameter-space connection and determine the covariant QFI. In Sec. \ref{sec_precision_bounds}, we derive bounds on the optimized QFI, determine its long-time behavior, and compare with an optimal Hermitian reference sensor at equal interrogation time and signal strength, showing no fundamental advantage. We summarize our findings in Sec. \ref{sec_conclusions}.

\section{Preliminaries}
\label{sec_quasi_hermitian_sensors}

In this section, we recall the theoretical framework for parameter estimation in quasi-Hermitian quantum systems and establish the notation used in the later sections. We first briefly discuss the physical metric and the associated Hermitian representation, followed by the covariant formulation of the QFI \cite{Arkhipov_2026}. We then summarize the results of Hamiltonian parameter estimation \cite{Pang_2014} that will be employed in our subsequent analysis.

\subsection{Quasi-Hermiticity and admissible metrics}
\label{subsec_quasi_hermitian_dynamics}

We consider an $N$-dimensional quantum sensor described by a parameter-dependent Hamiltonian $H(\theta)$, where $\theta$ is the unknown real parameter to be estimated. Throughout this work, we assume that $H(\theta)$ is smooth and possesses a real and nondegenerate spectrum over an open parameter interval $\mathcal{I}$. Under these conditions, the quasi-Hermiticity condition in Eq. (\ref{quasi_hermiticity}), now written as $H^\dagger(\theta)\Theta(\theta)=\Theta(\theta)H(\theta)$, admits positive-definite metrics $\Theta(\theta)$ throughout $\mathcal{I}$. We consider protocols in which $\theta$ remains constant during each interrogation. Consequently, although the physical inner product $\langle\psi|\phi\rangle_\Theta
= \langle\psi|\Theta|\phi\rangle$ may depend on $\theta$, it is independent of time and the evolution generated by $H(\theta)$ preserves the physical norm [Eq. (\ref{norm_conservation})].

\vspace{2mm}

To characterize the admissible metrics, we introduce the
right and left eigenvectors of $H$, defined through
\begin{equation}
\begin{aligned}
H(\theta)|\psi_n(\theta)\rangle
&=E_n(\theta)|\psi_n(\theta)\rangle,\\
H^\dagger(\theta)|\phi_n(\theta)\rangle
&=E_n(\theta)|\phi_n(\theta)\rangle,
\end{aligned}
\label{biorthogonal_eigenvectors}
\end{equation}
where $E_n\in\mathbb R$. The eigenvectors can be chosen to satisfy the biorthogonality and completeness relations
\cite{Mostafazadeh_2002,Mostafazadeh_2010,Brody_2014}
\begin{equation}
\langle\phi_m|\psi_n\rangle=\delta_{mn}, \quad
\sum_n|\psi_n\rangle\langle\phi_n|
=
\sum_n|\phi_n\rangle\langle\psi_n|=I.
\label{biorthogonal_completeness}
\end{equation}
Taking the matrix element of Eq. (\ref{quasi_hermiticity}) between two right eigenvectors and using Eq. (\ref{biorthogonal_eigenvectors}) gives $(E_m-E_n) \langle\psi_m|\Theta|\psi_n\rangle = 0$. Since the spectrum is nondegenerate and $\Theta$ is positive definite, we obtain
\begin{equation}
\langle\psi_m(\theta)|\Theta(\theta)|\psi_n(\theta)\rangle=w_n(\theta)\delta_{mn},\quad \quad
w_n(\theta)>0,
\label{metric_weights}
\end{equation}
where we call $\{w_n\}$ the metric weights, a priori undetermined. Using the completeness relations in Eq. (\ref{biorthogonal_completeness}), the general metric can therefore be expressed as
\begin{equation}
\Theta(\theta)=
\sum_{n=1}^{N}
w_n(\theta)|\phi_n(\theta)\rangle
\langle\phi_n(\theta)|.
\label{general_metric}
\end{equation}
Every operator of the form in Eq. (\ref{general_metric}) with strictly positive weights $\{w_n\}$ is positive definite and satisfies Eq. (\ref{quasi_hermiticity}). Since an overall positive rescaling of the metric leaves normalized physical probabilities unchanged, Eq. (\ref{general_metric}) contains, at each value of $\theta$, $N-1$ independent relative metric weights that are not determined by the Hamiltonian. In the following, we consider smooth metrics and fix overall normalization.

\subsection{Hermitian representation and parameter-space connection}
\label{subsec_hermitian_representation}

For a given smooth metric, a quasi-Hermitian system admits an equivalent Hermitian representation through a smooth, invertible Dyson map $\Omega(\theta)$ satisfying \cite{Mostafazadeh_2008,Mostafazadeh_2010,Ghosh_2026a}
\begin{equation}
\Theta(\theta)=\Omega^\dagger(\theta)\Omega(\theta),
\label{dyson_map}
\end{equation}
and the associated Hermitian Hamiltonian and state vector are given by
\begin{align}
h(\theta)&=\Omega(\theta)H(\theta)\Omega^{-1}(\theta),
\nonumber\\
|\Psi(\theta)\rangle&=\Omega(\theta)|\psi(\theta)\rangle.
\label{hermitian_representation}
\end{align}
The transformation in Eq. (\ref{hermitian_representation}) preserves the physical inner product $\langle\psi|\phi\rangle_\Theta
= \langle\psi|\Theta|\phi\rangle$, as follows from Eq. (\ref{dyson_map}). However, Eq. (\ref{dyson_map}) does not determine the Dyson map uniquely, since any two Dyson maps for a given metric are related by a unitary transformation (see \cite{Ghosh_2026a} for an exhaustive general classification of the nonuniqueness of Dyson maps)
\begin{equation}
\widetilde{\Omega}(\theta)=U(\theta)\Omega(\theta),
\qquad U^\dagger(\theta)U(\theta)=I.
\label{dyson_unitary_freedom}
\end{equation}
We call a ``laboratory'' identification a rule specifying, for every $\theta$, which quasi-Hermitian state, say, $|\psi_0(\theta)\rangle$, represents a given state preparation held fixed in the laboratory, say, $|\Psi_0\rangle = \Omega(\theta)|\psi_0(\theta)\rangle$, and also which quasi-Hermitian operators represent given fixed laboratory measurements. A Dyson map $\Omega(\theta)$ supplies this rule and determines the physical Hamiltonian $h(\theta)=\Omega(\theta)H(\theta)\Omega^{-1}(\theta)$ relative to those preparations and measurements, though this map is a priori not unique. In other words, without additional input to determine the Dyson map, say, up to an inconsequential phase factor, we generally cannot identify which Hermitian representative $h(\theta)=\Omega(\theta)H(\theta)\Omega^{-1}(\theta)$ describes the sensor relative to fixed laboratory preparations and measurements and hence cannot determine its estimation precision only from the knowledge of $H(\theta)$ and $\Theta(\theta)$.

\vspace{2mm}

While the metric gives the inner product at each value of $\theta$, to compare states at nearby values, we also need to identify the state vectors that describe the same laboratory preparation. In particular, if $\Omega(\theta)$ maps states into a fixed laboratory Hilbert space, a preparation $|\Psi_0\rangle$ held fixed in that space is represented by $|\psi_0(\theta)\rangle=\Omega^{-1}(\theta)|\Psi_0\rangle$ in the quasi-Hermitian representation. To describe how a general state changes, we differentiate $\Omega|\psi\rangle$ and express the result back in the quasi-Hermitian representation by multiplying by $\Omega^{-1}$. The product rule for the derivative then gives the covariant derivative
\cite{Mostafazadeh_2018,Ju_2024,Arkhipov_2026,Arkhipov_2026a,Das_2026,Wang_2026}
\begin{equation}
D_\theta=\partial_\theta+\Gamma_\theta,
\qquad
\Gamma_\theta=\Omega^{-1}\partial_\theta\Omega,
\label{metric_connection}
\end{equation}
where $\Gamma_\theta$ is the parameter-space connection. It satisfies the metric-compatibility condition $\partial_\theta\Theta = \Gamma_\theta^\dagger\Theta+\Theta\Gamma_\theta$, as follows by differentiating Eq. (\ref{dyson_map}). 

\vspace{2mm}

Intriguingly, if both the Dyson maps $\Omega$ and $\widetilde{\Omega}$ in Eq. (\ref{dyson_unitary_freedom}) map into a common laboratory representation, with preparations and measurements held fixed independent of $\theta$, their connections in Eq. (\ref{metric_connection}) are related by
\begin{equation}
\widetilde{\Gamma}_\theta = \Gamma_\theta+\Omega^{-1}U^\dagger(\partial_\theta U)\Omega,
\label{connection_under_unitary}
\end{equation}
meaning that a parameter-dependent unitary transformation generally changes the connection without changing the metric. Therefore, Eqs. (\ref{general_metric}) and
(\ref{connection_under_unitary}) identify two distinct freedoms in the specification of a quasi-Hermitian sensor, namely, 
\begin{itemize}
    \item Choice of the physical
     metric in Eq. (\ref{general_metric}). 
    \item Choice of the parameter-space connection in Eq. (\ref{connection_under_unitary}), an ambiguity that persists even when the metric has been fixed, since the Dyson map is ambiguous due to the unitary freedom in Eq. (\ref{dyson_unitary_freedom}).
\end{itemize}

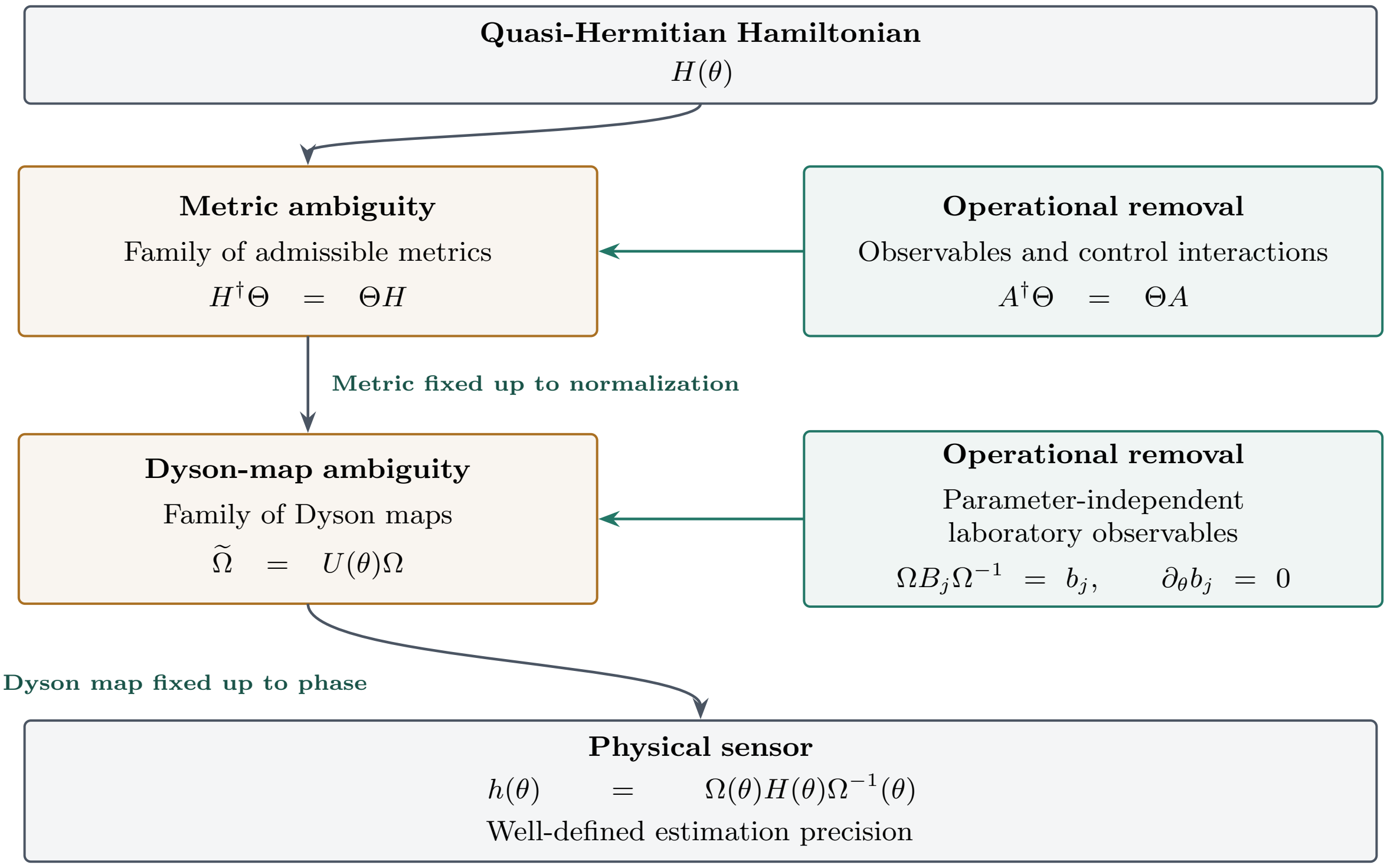
\begin{figure*}[t!]
\centering

\definecolor{QHamber}{RGB}{170,112,35}
\definecolor{QHgreen}{RGB}{35,119,103}
\definecolor{QHslate}{RGB}{75,85,99}

\begin{tikzpicture}[
    x=1cm,y=1cm,
    font=\small,
    >=Stealth,
    line width=0.75pt,
    ambiguity/.style={
        draw=QHamber,
        fill=QHamber!7,
        rounded corners=2pt,
        text width=6.2cm,
        minimum height=1.9cm,
        align=center,
        inner sep=4pt,
        outer sep=0pt
    },
    calibration/.style={
        draw=QHgreen,
        fill=QHgreen!7,
        rounded corners=2pt,
        text width=6.2cm,
        minimum height=1.9cm,
        align=center,
        inner sep=4pt,
        outer sep=0pt
    },
    endpoint/.style={
        draw=QHslate,
        fill=QHslate!6,
        rounded corners=2pt,
        text width=14.8cm,
        align=center,
        inner sep=5pt,
        outer sep=0pt
    },
    resolved/.style={
        font=\scriptsize,
        text=QHgreen!70!black,
        align=center,
        inner sep=2pt
    },
    flow/.style={
        ->,
        draw=QHslate,
        line width=0.85pt,
        shorten >=0.4pt
    }
]

\node[endpoint] (H) at (0,0)
{
    \textbf{Quasi-Hermitian Hamiltonian}\\[2pt]
    $H(\theta)$
};

\node[ambiguity] (metric) at (-4.4,-2.2)
{
    \textbf{Metric ambiguity}\\[4pt]
    Family of admissible metrics\\[4pt]
    $H^\dagger\Theta=\Theta H$\\
};

\node[calibration] (metriccal) at (4.4,-2.2)
{
    \textbf{Operational removal}\\[4pt]
    Observables and control interactions\\[4pt]
    $A^\dagger\Theta=\Theta A$\\
};

\node[ambiguity] (connection) at (-4.4,-5.2)
{
    \textbf{Dyson-map ambiguity}\\[4pt]
    Family of Dyson maps\\[4pt]
    $\widetilde{\Omega}=U(\theta)\Omega$\\
};

\node[calibration] (connectioncal) at (4.4,-5.2)
{
    \textbf{Operational removal}\\[4pt]
    Parameter-independent laboratory observables\\[4pt]
    $\Omega B_j\Omega^{-1}=b_j,
    \qquad \partial_\theta b_j=0$
};

\node[endpoint] (sensor) at (0,-8.25)
{
    \textbf{Physical sensor}\\[3pt]
    $h(\theta)=\Omega(\theta)H(\theta)\Omega^{-1}(\theta)$\\[3pt]
    Well-defined estimation precision
};

\coordinate (topmid) at
    ($(H.south)!0.5!(metric.north)$);

\draw[flow]
    (H.south)
    .. controls (H.south |- topmid)
    and (metric.north |- topmid) ..
    (metric.north);

\draw[flow]
    (metric.south) -- (connection.north);

\node[resolved,anchor=west] at
    ($(metric.south)!0.5!(connection.north)+(0.18,0)$)
    {\bf Metric fixed up to normalization};

\coordinate (bottommid) at
    ($(connection.south)!0.5!(sensor.north)$);

\draw[flow]
    (connection.south)
    .. controls (connection.south |- bottommid)
    and (sensor.north |- bottommid) ..
    (sensor.north);

\node[resolved,anchor=east] at
    ($(bottommid)+(-1.45,-0.25)$)
    {\bf Dyson map fixed up to phase};

\draw[flow,QHgreen]
    (metriccal.west) -- (metric.east);

\draw[flow,QHgreen]
    (connectioncal.west) -- (connection.east);

\end{tikzpicture}

\caption{Schematic representation of the two ambiguities in quasi-Hermitian quantum sensing and their operational removal. Additional physical observables and control interactions constrain the admissible metrics, while independently characterized fixed laboratory observables constrain the parameter-space connection. For sufficiently complete ``calibration'', as discussed in Secs. \ref{sec_metric_calibration} and \ref{sec_operational_qfi}, the metric is determined up to normalization. With this normalization fixed, the connection is determined up to the scalar phase contribution in Eq. (\ref{connection_uniqueness}). This fixes the QFI for the specified sensing protocol.}
\label{fig1}

\end{figure*}

These two ambiguities and their operational removal are illustrated schematically in Fig. \ref{fig1} and will be addressed in Secs. \ref{sec_metric_calibration} and \ref{sec_operational_qfi}. Before that, however, we take a brief detour by recalling some known results concerning parameter estimation which will be useful for our subsequent analysis. 

\subsection{Measurement statistics and covariant QFI}
\label{subsec_covariant_qfi}

The estimation of $\theta$ proceeds through measurements on the state of the sensor following its interaction with the unknown parameter. Let $\{M_\mu(\theta)\}$ denote a positive operator-valued measure (POVM) in the metric Hilbert space, with $\Theta M_\mu\geq0$ and $\sum_\mu M_\mu=I$. The probability of obtaining the outcome $\mu$ is then
\begin{equation}
p_\mu(\theta)=
\frac{\langle\psi(\theta)|\Theta(\theta)M_\mu(\theta)
|\psi(\theta)\rangle}
{\langle\psi(\theta)|\Theta(\theta)|\psi(\theta)\rangle},
\label{metric_measurement_probability}
\end{equation}
and the classical Fisher information is \cite{Braunstein_1994,Paris_2009}
\begin{equation}
\mathcal{F}_{\mathrm{cl}}(\theta)
=
\sum_{\mu:p_\mu(\theta)>0}
\frac{[\partial_\theta p_\mu(\theta)]^2}
{p_\mu(\theta)}.
\label{metric_classical_fisher}
\end{equation}
For $\nu$ independent repetitions of the measurement, the variance of a locally unbiased estimator satisfies the Cram\'er-Rao bound $\mathrm{Var}(\widehat{\theta})\geq 1/[\nu\mathcal{F}_{\mathrm{cl}}(\theta)]$. For a pure state normalized with respect to the metric, i.e., $\langle\psi|\Theta|\psi\rangle=1$, the covariant QFI introduced in \cite{Arkhipov_2026} is
\begin{equation}
\mathcal{F}_{\mathrm{cov}}[\psi]
=4\big[\langle D_\theta\psi|\Theta|D_\theta\psi\rangle - |\langle\psi|\Theta|D_\theta\psi\rangle|^2 \big].
\label{covariant_qfi}
\end{equation}
Using Eqs. (\ref{hermitian_representation}) and (\ref{metric_connection}), one has $\partial_\theta|\Psi\rangle
=\Omega D_\theta|\psi\rangle$.
So as a consequence, Eq. (\ref{covariant_qfi}) coincides with the conventional QFI of the state in the Hermitian representation \cite{Arkhipov_2026}, i.e.,
\begin{equation}
\mathcal{F}_{\mathrm{cov}}[\psi]
=
\mathcal{F}_Q[\Omega\psi].
\label{covariant_hermitian_qfi_equivalence}
\end{equation}
The operational meaning of
Eq. (\ref{covariant_hermitian_qfi_equivalence}) is particularly transparent when the Hermitian representation is identified with a fixed laboratory
Hilbert space. A parameter-independent laboratory POVM $\{\Pi_\mu\}$ is represented in the metric Hilbert space by
\begin{equation}
M_\mu(\theta)=
\Omega^{-1}(\theta)\Pi_\mu\Omega(\theta).
\label{metric_povm}
\end{equation}
For a normalized state, substituting Eq. (\ref{metric_povm}) into Eq. (\ref{metric_measurement_probability}) and using Eqs. (\ref{dyson_map}) and (\ref{hermitian_representation}) gives
\begin{equation}
p_\mu(\theta)
=
\langle\psi|\Theta M_\mu|\psi\rangle
=
\langle\Psi|\Pi_\mu|\Psi\rangle.
\label{operational_probabilities}
\end{equation}
Although $M_\mu(\theta)$ may depend on $\theta$ in Eq. (\ref{metric_povm}), it represents the fixed laboratory POVM $\{\Pi_\mu\}$, which can be implemented without knowing $\theta$ and satisfies $\partial_\theta\Pi_\mu=0$. This dependence therefore supplies no additional measurement-encoding contribution of the kind possible for intrinsically parameter-dependent laboratory POVMs \cite{Seveso_2017}. Maximizing Eq. (\ref{metric_classical_fisher}) over all laboratory POVMs at a nominal operating point, while holding the measurement fixed when evaluating the parameter derivative, gives the conventional QFI \cite{Braunstein_1994,Paris_2009} and hence, by Eq. (\ref{covariant_hermitian_qfi_equivalence}), the covariant QFI. The corresponding quantum Cram\'er-Rao bound is $\mathrm{Var}(\widehat{\theta})\geq 1/[\nu\mathcal{F}_{\mathrm{cov}}(\theta)]$. Throughout this work, the QFI quantifies the ultimate local estimation precision under optimization over fixed, i.e., parameter-independent, laboratory POVMs $\{\Pi_\mu\}$ ($\partial_\theta\Pi_\mu=0$), although we also discuss parameter-dependent laboratory POVMs, which can add readout-encoding contributions beyond the state QFI \cite{Seveso_2017} when diagnosing the operational status of instantaneous energy projectors in Secs. \ref{subsec_metrological_metric_ambiguity}, \ref{subsec_fixed_vs_moving_readouts}, and \ref{subsec_nonreciprocal_sensor}.

\subsection{Hamiltonian parameter encoding}
\label{subsec_hamiltonian_parameter_encoding}

We now consider the estimation precision attainable when the unknown parameter is encoded through unitary Hamiltonian evolution in the physical Hilbert space, without additional control or postselection during the interrogation. We consider a normalized, parameter-independent laboratory initial state $|\Psi_0\rangle$, corresponding to $|\psi_0(\theta)\rangle=\Omega^{-1}(\theta)|\Psi_0\rangle$ in the metric Hilbert space or quasi-Hermitian representation. After a fixed interrogation time $t$, the laboratory state is
\begin{equation}
|\Psi(\theta,t)\rangle
=
U_\theta(t)|\Psi_0\rangle,
\qquad
U_\theta(t)=e^{-ih(\theta)t}.
\label{lab_state_evolution}
\end{equation}
The Hermitian generator of local parameter translations associated with Eq. (\ref{lab_state_evolution}) is defined as \cite{Pang_2014}
\begin{equation}
G_\theta(t) =
iU_\theta^\dagger(t)\partial_\theta U_\theta(t) =
\int_0^t ds 
e^{ihs}(\partial_\theta h)e^{-ihs},
\label{local_generator}
\end{equation}
and because the initial state is held fixed, the derivative of the final state is $\partial_\theta|\Psi\rangle=-iU_\theta(t)G_\theta(t)|\Psi_0\rangle$. While its squared norm is the initial expectation of $G_\theta^2$, its squared overlap with $|\Psi\rangle$ is the square of the initial expectation of $G_\theta$ \cite{Pang_2014}. The pure-state QFI is defined to be four times the difference between these quantities, namely, four times the variance of $G_\theta$ in the initial state
\cite{Braunstein_1994,Paris_2009,Pang_2014}. Using Eq. (\ref{covariant_hermitian_qfi_equivalence}), we therefore have
\begin{equation}
\mathcal{F}_{\mathrm{cov}}(\theta,t)
=
4\left[
\langle G_\theta^2\rangle_0
-
\langle G_\theta\rangle_0^2
\right],
\label{qfi_generator_variance}
\end{equation}
where $\langle X\rangle_0=\langle\Psi_0|X|\Psi_0\rangle$. The maximum of Eq. (\ref{qfi_generator_variance}) over pure laboratory initial states is determined by
the spectral width of $G_\theta$ \cite{Pang_2014} as
\begin{equation}
\mathcal{F}_{\mathrm{cov}}^{\max}(\theta,t)
=
\left[
\lambda_{\max}(G_\theta)
-
\lambda_{\min}(G_\theta)
\right]^2.
\label{optimized_qfi}
\end{equation}
This maximum is attained by an equally weighted superposition of eigenstates of $G_\theta$ corresponding to its largest and smallest eigenvalues. For a fixed laboratory realization, the convexity of the conventional QFI implies that restricting the optimization to pure states entails no loss of generality over parameter-independent mixed laboratory initial states under unitary evolution. As in conventional local quantum estimation theory, the initial state may be optimized at a nominal operating point but is held fixed when evaluating the parameter derivative.

\section{Metric ambiguity and its operational removal}
\label{sec_metric_calibration}

As discussed in Sec. \ref{subsec_quasi_hermitian_dynamics},
the Hamiltonian of a quasi-Hermitian sensor admits a family of positive-definite metrics characterized by the relative weights in Eq. (\ref{general_metric}). In this section, we examine how the freedom in choosing these weights affects the statistical description of the sensor and establish how independently characterized observables and control interactions can constrain the physical metric.

\subsection{Metrological consequences of metric ambiguity}
\label{subsec_metrological_metric_ambiguity}

We begin with the simple observation that Eqs. (\ref{metric_measurement_probability}) and (\ref{metric_classical_fisher}) indicate that the Fisher information generally depends on the metric through both the measurement probabilities and their response to the unknown parameter. To examine this dependence, we vary the metric while holding the state vector $|\psi(\theta)\rangle$ and the energy projectors $M_n(\theta)$ fixed across metrics. The laboratory state $|\Psi(\theta)\rangle$ is obtained by normalizing $\Omega(\theta)|\psi(\theta)\rangle$ and can vary across metrics. Mapping $M_n(\theta)$ into the laboratory frame yields the energy projectors $\Pi_n(\theta)=\Omega(\theta)M_n(\theta)\Omega^{-1}(\theta)$, which project onto the normalized vectors obtained from $\Omega(\theta)|\psi_n(\theta)\rangle$. Unlike the fixed laboratory POVMs $\{\Pi_\mu\}$ of Sec. \ref{subsec_covariant_qfi} ($\partial_\theta\Pi_\mu=0$), these instantaneous energy projectors generally depend on $\theta$ whenever the laboratory energy eigenbasis varies with $\theta$. In the quasi-Hermitian representation, the energy projectors are
\begin{equation}
M_n(\theta)=|\psi_n(\theta)\rangle\langle\phi_n(\theta)|,
\label{energy_measurement_projectors}
\end{equation}
where $|\psi_n\rangle$ and $|\phi_n\rangle$ are the right and left eigenvectors defined in Eq. (\ref{biorthogonal_eigenvectors}). Importantly, these projectors constitute an admissible measurement for every positive metric of the form given in Eq. (\ref{general_metric}), since using Eqs. (\ref{biorthogonal_completeness}) and (\ref{general_metric}), we obtain
\begin{equation}
\Theta M_n=M_n^\dagger\Theta
=w_n|\phi_n\rangle\langle\phi_n|,
\label{energy_projector_metric}
\end{equation}
which is positive semidefinite, while $\sum_n M_n=I$.
Expanding the state of the sensor in the right eigenbasis as $|\psi(\theta)\rangle=\sum_n c_n(\theta)
|\psi_n(\theta)\rangle$ and substituting Eqs. (\ref{general_metric}) and (\ref{energy_measurement_projectors}) into
Eq. (\ref{metric_measurement_probability}), we obtain
\begin{equation}
p_n(\theta)=
\frac{w_n(\theta)|c_n(\theta)|^2}
{\sum_m w_m(\theta)|c_m(\theta)|^2},
\label{metric_energy_probabilities}
\end{equation}
showing that the outcome probabilities generally depend on the relative metric weights $\{w_n(\theta)\}$. For illustration, we consider a state whose support remains confined to two energy eigenstates over a neighborhood of $\theta$. Using $p_1+p_2=1$, the Fisher
information in Eq. (\ref{metric_classical_fisher})
can be expressed as
\begin{equation}
\mathcal{F}_{\mathrm{cl}}(\theta)
=
\frac{(\partial_\theta p_2)^2}{p_1p_2}
=
p_1p_2\left[
\partial_\theta\ln\frac{p_2}{p_1}
\right]^2,
\label{metric_binary_fisher}
\end{equation}
where we assume that both the probabilities are nonzero. Since Eq. (\ref{metric_energy_probabilities}) gives $p_2/p_1=w_2|c_2|^2/(w_1|c_1|^2)$, Eq. (\ref{metric_binary_fisher}) immediately yields
\begin{equation}
\mathcal{F}_{\mathrm{cl}}(\theta)
=
p_1p_2
\left[
\partial_\theta\ln\frac{w_2}{w_1}
+
\partial_\theta\ln\frac{|c_2|^2}{|c_1|^2}
\right]^2.
\label{metric_fisher_decomposition}
\end{equation}
The above-mentioned dependence on the metric weights should not be confused with the freedom to normalize the biorthogonal eigenvectors. For instance, under the rescaling $|\psi_n\rangle\mapsto f_n(\theta)|\psi_n\rangle$ and $|\phi_n\rangle\mapsto |\phi_n\rangle/f_n^*(\theta)$, with $f_n(\theta)\neq0$, the metric and state are represented by the transformed weights $w_n\mapsto |f_n|^2w_n$ and coefficients $c_n\mapsto c_n/f_n$, respectively. The products $w_n|c_n|^2$ in Eq. (\ref{metric_energy_probabilities}) are therefore invariant, as is the Fisher information in Eq. (\ref{metric_fisher_decomposition}), although the two logarithmic derivatives appearing in the latter expression are not separately invariant.

\vspace{2mm}

Note that, for a fixed quasi-Hermitian state $|\psi(\theta)\rangle$, the probabilities in Eq. (\ref{metric_energy_probabilities}) and the classical Fisher information in Eq. (\ref{metric_fisher_decomposition}) depend only on the relative metric weights $\{w_n(\theta)\}$ and are invariant under unitary changes of the Dyson map $\Omega(\theta)\mapsto U(\theta)\Omega(\theta)$, thereby isolating the statistical effect of metric ambiguity. Whether the energy projectors $M_n(\theta)$ represent a fixed laboratory readout [Eq. (\ref{metric_povm})] or a $\theta$-dependent laboratory POVM, however, depends on how $\Pi_n(\theta)=\Omega(\theta)M_n(\theta)\Omega^{-1}(\theta)$ varies with $\theta$ and therefore on the Dyson map and parameter-space connection; we return to this crucial readout distinction in Sec. \ref{subsec_fixed_vs_moving_readouts}, after first addressing the metric ambiguity.

\subsection{Determination of the physical metric}
\label{subsec_metric_weight_determination}

The ambiguity in the metric can be removed by specifying additional physical observables that must be self-adjoint with respect to the physical inner product \cite{Scholtz_1992,Mostafazadeh_2006,Geyer_2008,Znojil_2025}. For an independently characterized observable $A$, the metric must satisfy
\begin{equation}
A^\dagger\Theta=\Theta A.
\label{observable_quasi_hermiticity}
\end{equation}
Similar constraints arise from externally controllable interactions. For a controlled Hamiltonian $H(\theta,\boldsymbol{\lambda})
=H(\theta)+\sum_\ell\lambda_\ell C_\ell(\theta)$, where $\lambda_\ell$ are independently adjustable real control amplitudes, requiring quasi-Hermiticity with respect to a metric independent of the control amplitudes yields
\begin{equation}
C_\ell^\dagger\Theta=\Theta C_\ell
\qquad\text{for all }\ell.
\label{controlled_quasi_hermiticity}
\end{equation}
These conditions impose constraints to reduce the metric freedom. Considering Eq. (\ref{observable_quasi_hermiticity}) for an observable operator $A$, we introduce the matrix elements $A_{mn}=\langle\phi_m|A|\psi_n\rangle$ in the biorthogonal eigenbasis of $H$. Taking the matrix
element of Eq. (\ref{observable_quasi_hermiticity})
between the right eigenvectors $|\psi_m\rangle$ and
$|\psi_n\rangle$ and using Eq. (\ref{metric_weights}), we obtain
\begin{equation}
w_m A_{mn}=w_n A_{nm}^*.
\label{metric_weight_constraint}
\end{equation}
For $m=n$, Eq. (\ref{metric_weight_constraint})
requires $A_{nn}$ to be real, whereas for $m\neq n$, the positivity of the metric weights implies that $A_{mn}$ vanishes if and only if $A_{nm}$ vanishes. Further, whenever these matrix elements are nonzero, Eq. (\ref{metric_weight_constraint}) determines the ratio
\begin{equation}
\frac{w_m}{w_n}=\frac{A_{nm}^*}{A_{mn}},
\label{relative_metric_weights}
\end{equation}
which must be real and positive. This procedure also applies to each additional observable and control interaction. Provided a common positive-definite metric exists, sufficiently many independent and mutually consistent ratios determine all the relative weights entering Eq. (\ref{general_metric}). More generally, at a given value of $\theta$, when a common positive-definite metric exists, it is unique up to normalization if and only if
the Hamiltonian and the additional observables and control operators with independently known operator representations constitute an irreducible family
\cite{Scholtz_1992,Mostafazadeh_2006}.\footnote{By irreducibility, we mean that the only subspaces invariant under every operator in the family are the null subspace and the full space.} Importantly, the quasi-Hermitian representations of the additional operators must be characterized independently of the metric to be determined or otherwise the argument becomes circular and does not lead to the removal of the metric ambiguity. We now illustrate the removal of the metric ambiguity with a simple example. 

\subsection{Illustration: Nonreciprocal two-level sensors}
\label{subsec_nonreciprocal_metric_calibration}

To illustrate how additional physical information can determine the metric of a quasi-Hermitian sensor, we consider the family of nonreciprocal two-level Hamiltonians studied in \cite{Arkhipov_2026}, which are given by
\begin{equation}
H(\theta)=
\begin{pmatrix}
0 & a(\theta)\\
b(\theta) & 0
\end{pmatrix},
\label{nonreciprocal_sensor}
\end{equation}
where we restrict ourselves to $a,b>0$, so that the eigenvalues $E_\pm(\theta)=\pm\sqrt{a(\theta)b(\theta)}$ are real and nondegenerate. Introducing $q(\theta)=\sqrt{a(\theta)/b(\theta)}$, we can choose the corresponding right and left eigenvectors satisfying Eq. (\ref{biorthogonal_completeness}) as
\begin{equation}
|\psi_\pm\rangle=
\begin{pmatrix}
1\\
\pm q^{-1}
\end{pmatrix},
\qquad
|\phi_\pm\rangle=
\frac{1}{2}
\begin{pmatrix}
1\\
\pm q
\end{pmatrix}.
\label{nonreciprocal_biorthogonal_eigenvectors}
\end{equation}
Substituting Eq. (\ref{nonreciprocal_biorthogonal_eigenvectors}) into the spectral representation of the metric in Eq. (\ref{general_metric}), we obtain
\begin{equation}
\Theta=
\frac{1}{4}
\begin{pmatrix}
w_++w_- & q(w_+-w_-)\\
q(w_+-w_-) & q^2(w_++w_-)
\end{pmatrix},
\label{nonreciprocal_general_metric}
\end{equation}
where $w_\pm>0$. Thus, apart from an overall normalization, the metric in Eq. (\ref{nonreciprocal_general_metric}) contains one undetermined parameter, namely, the ratio $w_+/w_-$. 

\vspace{2mm}

In order to fix this ambiguity, let us suppose that the two basis states used to write $H(\theta)$ represent physically distinguishable population states such that their population imbalance is independently characterized by the observable operator
\begin{equation}
A_z=
\begin{pmatrix}
1 & 0\\
0 & -1
\end{pmatrix}.
\label{nonreciprocal_population_observable}
\end{equation}
The requirement that $A_z$ be self-adjoint with respect to the physical inner product imposes an additional constraint on the metric through Eq. (\ref{observable_quasi_hermiticity}). Using Eq. (\ref{nonreciprocal_biorthogonal_eigenvectors}), we observe that $A_z|\psi_\pm\rangle=|\psi_\mp\rangle$. Thus, the matrix representation of $A_z$ in
the biorthogonal energy eigenbasis is
\begin{equation}
\left[\langle\phi_m|A_z|\psi_n\rangle\right]_{m,n=\pm}
=
\begin{pmatrix}
0 & 1\\
1 & 0
\end{pmatrix},
\label{nonreciprocal_population_biorthogonal}
\end{equation}
so the relative-weight condition of Eq. (\ref{relative_metric_weights}) gives
\begin{equation}
\frac{w_+}{w_-}
=
\frac{\langle\phi_-|A_z|\psi_+\rangle^*}
{\langle\phi_+|A_z|\psi_-\rangle}
=1.
\label{nonreciprocal_metric_weight_ratio}
\end{equation}
If we choose $w_+=w_-=2$ to fix the overall normalization, the general metric in Eq. (\ref{nonreciprocal_general_metric}) reduces to
\begin{equation}
\Theta(\theta)=
\begin{pmatrix}
1 & 0\\
0 & a(\theta)/b(\theta)
\end{pmatrix}.
\label{arkhipov_metric}
\end{equation}
The physical origin of this restriction can be understood as follows. Since the two population-basis states are eigenstates of the physical observable in Eq. (\ref{nonreciprocal_population_observable}) with distinct eigenvalues, they must be orthogonal with respect to the physical inner product, thereby excluding all nondiagonal metrics in Eq. (\ref{nonreciprocal_general_metric}). The metric in Eq. (\ref{arkhipov_metric}) coincides with that employed in \cite{Arkhipov_2026}. In particular, for the multiplicative parameter encoding $a(\theta)=\theta\delta^{-1}$ and $b(\theta)=\theta\delta$, with $\delta>0$ and $\theta>0$, Eq. (\ref{arkhipov_metric}) gives
\begin{equation}
\Theta_{\mathrm{mult}}=
\begin{pmatrix}
1 & 0\\
0 & \delta^{-2}
\end{pmatrix},
\label{multiplicative_sensor_metric}
\end{equation}
which is independent of the unknown parameter.
On the other hand, for the additive parameter encoding
$a(\theta)=\delta^{-1}+\theta$ and $b(\theta)=\delta+\theta$, with $\delta>0$ and $\theta>-\min(\delta,\delta^{-1})$, we obtain
\begin{equation}
\Theta_{\mathrm{add}}(\theta)=
\begin{pmatrix}
1 & 0\\
0 & \dfrac{\delta^{-1}+\theta}{\delta+\theta}
\end{pmatrix},
\label{additive_sensor_metric}
\end{equation}
which generally depends on $\theta$. Thus, requiring $A_z$ to be self-adjoint in the physical inner product uniquely determines the metric, up to normalization, for both the parameter encodings. Here, the specification of the population observable in Eq. (\ref{nonreciprocal_population_observable}) constitutes an additional physical assumption concerning the realization of the sensor. As we show in the following section, however, even after $A_z$ fixes the metric $\Theta$ up to a normalization, an ambiguity in the parameter-space connection $\Gamma_\theta$ remains, with direct consequences for the attainable estimation precision.

\section{Connection ambiguity and its operational removal}
\label{sec_operational_qfi}

We begin this section by summarizing that the metric-fixing procedure developed in Sec. \ref{sec_metric_calibration} determines the physical metric when sufficient information about the sensor is available, such as additional observables beyond the Hamiltonian, and control interactions. However, Eq. (\ref{connection_under_unitary})
demonstrates that even a uniquely determined metric does not generally determine the parameter-space connection entering the covariant QFI in Eq. (\ref{covariant_qfi}). This leads to a second ambiguity concerning quasi-Hermitian quantum sensors, even when the metric operator has been fixed. The physical significance of this ambiguity depends on how the unitary freedom in Eq. (\ref{dyson_unitary_freedom}) is interpreted. Two principal interpretations arise, as we outline below. 

\subsection{Passive coordinate changes versus distinct laboratory realizations}
\label{subsec_dyson_interpretations}

First, we suppose that $U(\theta)$ in Eq. (\ref{dyson_unitary_freedom}) changes only the coordinates used to describe the experiment. The laboratory preparation $|\Psi_0\rangle$, evolved state $|\Psi\rangle$, and readout $\{\Pi_\mu\}$ must then all be transformed together, with $|\widetilde{\Psi}\rangle=U|\Psi\rangle$ and $\widetilde{\Pi}_\mu=U\Pi_\mu U^\dagger$, where the ``tildes'' indicate the transformed Hermitian representation. In particular, in this interpretation, a laboratory preparation $|\Psi_0\rangle$ held fixed by the laboratory apparatus is represented in the transformed coordinates by $|\widetilde{\Psi}_0(\theta)\rangle=U(\theta)|\Psi_0\rangle$. If $U(\theta)$ is parameter dependent, the vector $|\widetilde{\Psi}_0(\theta)\rangle$ generally varies with $\theta$ even though the physical preparation does not.\footnote{Keeping the state vector and readout fixed with respect to $\theta$ instead corresponds to the second interpretation of different laboratory realizations discussed in the next paragraph.} In this case, we have
$[\partial_\theta-(\partial_\theta U)U^\dagger]|\widetilde{\Psi}\rangle=U\partial_\theta|\Psi\rangle$, where $U\partial_\theta|\Psi\rangle$ describes the change of the sensor state, while $(\partial_\theta U)U^\dagger
|\widetilde{\Psi}\rangle$ arises solely because the transformation in Eq. (\ref{dyson_unitary_freedom}) depends on $\theta$. As a consequence, when $U(\theta)$ changes only the representation of the experiment, its QFI must be evaluated using the corrected ``covariant'' derivative or equivalently using $|\Psi\rangle$ in the original laboratory representation as in
Eq. (\ref{covariant_hermitian_qfi_equivalence}). One must be particularly careful with this since using $\widetilde\Gamma_\theta$ from Eq. (\ref{connection_under_unitary}) directly in Eq. (\ref{covariant_qfi}) would instead count the change of representation as a physical signal. So in this first interpretation, the physical laboratory frame defined by the preparation and measurement devices is unchanged, while only the mathematical representation used to describe the experiment has changed.

\vspace{2mm}

\begin{figure*}[t!]
\centering
\begingroup
\definecolor{QHamber}{RGB}{170,112,35}
\definecolor{QHgreen}{RGB}{35,119,103}
\definecolor{QHslate}{RGB}{75,85,99}

\begin{tikzpicture}[
    x=\linewidth,
    y=1cm,
    font=\small,
    >=Stealth,
    line width=0.75pt,
    qh box/.style={
        rounded corners=2pt,
        align=center,
        inner sep=4pt,
        outer sep=0pt
    },
    qh model/.style={
        qh box,
        draw=QHslate,
        fill=QHslate!6,
        text width=0.48\linewidth,
        inner sep=5pt
    },
    qh representative/.style={
        qh box,
        draw=QHamber,
        fill=QHamber!7,
        text width=0.31\linewidth,
        minimum height=1.35cm
    },
    qh interpretation/.style={
        qh box,
        draw=QHslate,
        fill=QHslate!6,
        text width=0.43\linewidth,
        minimum height=2.12cm
    },
    qh selection/.style={
        qh box,
        draw=QHgreen,
        fill=QHgreen!7,
        text width=0.91\linewidth,
        inner sep=5pt
    },
    qh heading/.style={
        anchor=north west,
        inner sep=0pt,
        outer sep=0pt,
        text=QHslate!85!black,
        font=\small\bfseries
    },
    qh relation/.style={
        align=center,
        inner sep=1pt,
        outer sep=0pt,
        text=QHslate!85!black
    },
    qh flow/.style={
        ->,
        draw=QHslate,
        line width=0.85pt,
        shorten >=0.4pt
    }
]

\coordinate (headingaxis) at (0.025,0);
\coordinate (modelaxis) at (0.50,0);
\coordinate (leftrepaxis) at (0.19,0);
\coordinate (rightrepaxis) at (0.81,0);
\node[qh heading] at (headingaxis) {(a) Nonunique Hermitian representatives};

\node[qh model,anchor=north] (model) at (0.50,-0.56) {
    \textbf{Quasi-Hermitian representation}\\[3pt]
    Hamiltonian $H(\theta)$ and metric $\Theta(\theta)$\\[3pt]
    $\Omega^\dagger\Omega=\widetilde\Omega^\dagger\widetilde\Omega=\Theta$
};

\coordinate (reptop) at ([yshift=-15mm]model.south);
\node[qh representative,anchor=north] (rep) at (leftrepaxis |- reptop) {
    \textbf{Hermitian representation}\\[4pt]
    $h=\Omega H\Omega^{-1}$
};
\node[qh representative,anchor=north] (otherrep) at (rightrepaxis |- reptop) {
    \textbf{Hermitian representation}\\[4pt]
    $\widetilde h=\widetilde\Omega H\widetilde\Omega^{-1}$
};

\coordinate (mapleft) at ($(model.south west)!0.20!(model.south east)$);
\coordinate (mapright) at ($(model.south west)!0.80!(model.south east)$);
\coordinate (leftmid) at ($(mapleft)!0.5!(rep.north)$);
\coordinate (rightmid) at ($(mapright)!0.5!(otherrep.north)$);

\draw[qh flow]
    (mapleft) .. controls (mapleft |- leftmid) and (rep.north |- leftmid) ..
    (rep.north);
\node[qh relation,anchor=south east] at ([xshift=-2mm,yshift=0.8mm]leftmid)
    {$\Omega(\theta)$};

\draw[qh flow]
    (mapright) .. controls (mapright |- rightmid) and (otherrep.north |- rightmid) ..
    (otherrep.north);
\node[qh relation,anchor=south west] at ([xshift=2mm,yshift=0.8mm]rightmid)
    {$\widetilde\Omega(\theta)=U(\theta)\Omega(\theta)$};

\coordinate (unitarymid) at ($(rep.east)!0.5!(otherrep.west)$);
\draw[qh flow,<->,shorten <=0.4pt] (rep.east) -- (otherrep.west);
\node[qh relation,anchor=south] at ([yshift=1.1mm]unitarymid)
    {$\widetilde h=UhU^\dagger$};
\node[qh relation,anchor=north,font=\scriptsize] at ([yshift=-1.1mm]unitarymid)
    {\bf Unitary equivalence at each $\theta$};

\coordinate (interpretlevel) at ([yshift=-5mm]rep.south);
\node[qh heading] (interpret) at (headingaxis |- interpretlevel)
    {(b) Two interpretations of Dyson-map nonuniqueness};

\coordinate (leftlabaxis) at (0.252,0);
\coordinate (rightlabaxis) at (0.748,0);
\coordinate (labtop) at ([yshift=-3mm]interpret.south);
\node[qh interpretation,anchor=north] (passive) at (leftlabaxis |- labtop) {
    \textbf{Same sensor, different coordinates}\\[3pt]
    The physical preparation and readout stay the same but their descriptions transform with $U(\theta)$:\\[3pt]
    $|\widetilde\Psi_0(\theta)\rangle=U(\theta)|\Psi_0\rangle$\\[2pt]
    $\widetilde\Pi_\mu(\theta)=U(\theta)\Pi_\mu U^\dagger(\theta)$\\[3pt]
    {\bf Result:} Same probabilities and physical QFI
};
\node[qh interpretation,anchor=north] (laboratory) at (rightlabaxis |- labtop) {
    \textbf{Different laboratory realizations}\\[3pt]
    Treat $h$ and $\widetilde h$ as different physical
    Hamiltonians in one fixed laboratory basis, i.e., use $|\Psi_0\rangle$ and $\{\Pi_\mu\}$ for both without transforming them with $U(\theta)$.\\[3pt]
    {\bf Result:} Their QFIs can differ
};

\path let \p1=(passive.south), \p2=(laboratory.south) in
    coordinate (selectionlevel) at (0,{min(\y1,\y2)-5mm});
\node[qh heading] (choose) at (headingaxis |- selectionlevel)
    {(c) Fixing the Dyson map with laboratory measurements};

\coordinate (selectiontop) at ([yshift=-3mm]choose.south);
\node[qh selection,anchor=north] (selection) at (modelaxis |- selectiontop) {
    For each fixed laboratory observable $b_j$, independently specify its quasi-Hermitian matrix $B_j(\theta)$.\\[4pt]
    $\Omega B_j(\theta)\Omega^{-1}
    =\widetilde\Omega B_j(\theta)\widetilde\Omega^{-1}=b_j
    \quad\Longrightarrow\quad[U,b_j]=0
    \quad\text{for every }j$\\[4pt]
    If the only unitaries commuting with all $b_j$ are overall phases, then\\[2pt]
    $\widetilde\Omega=e^{i\varphi(\theta)}\Omega
    \quad\Longrightarrow\quad\widetilde h=h$
    \qquad \textbf{Unique laboratory Hamiltonian}
};
\draw[qh flow,draw=QHgreen]
    (laboratory.south) -- (rightlabaxis |- selection.north);
\end{tikzpicture}
\endgroup

\caption{Dyson-map freedom for a given metric: (a) The maps $\Omega$ and $\widetilde\Omega=U(\theta)\Omega$ yield Hermitian Hamiltonians that are unitarily equivalent at each $\theta$. (b) The unitary relation in (a) has two interpretations. The left box shows the same sensor in a different representation, for which transforming the Hamiltonian, preparation, and readout together preserves the outcome probabilities and the physical QFI. In the left box, the physical state derivative in the transformed coordinates is $[\partial_\theta-(\partial_\theta U)U^\dagger]|\widetilde\Psi\rangle=U\partial_\theta|\Psi\rangle$; using $\partial_\theta|\widetilde\Psi\rangle$ alone would mistake a change of coordinates for a physical signal. The right box compares $h$ and $\widetilde h$ with a given fixed laboratory preparation and readout, for which a parameter-dependent $U(\theta)$ can then give different sensing dynamics and different QFIs. (c) Independently known quasi-Hermitian matrices $B_j(\theta)$ of fixed laboratory observables $b_j$ restrict the remaining unitaries to those that commute with every $b_j$. If the only such unitaries are overall phases, the Dyson map is determined up to phase and the laboratory Hamiltonian is unique. Throughout the figure, $H$, $\Theta$, $\Omega$, $\widetilde\Omega$, $U$, $h$, $\widetilde h$, and $B_j$ depend on $\theta$, while the untilded $|\Psi_0\rangle$, $\Pi_\mu$, and $b_j$ are fixed laboratory quantities.}
\label{fig2}
\end{figure*}
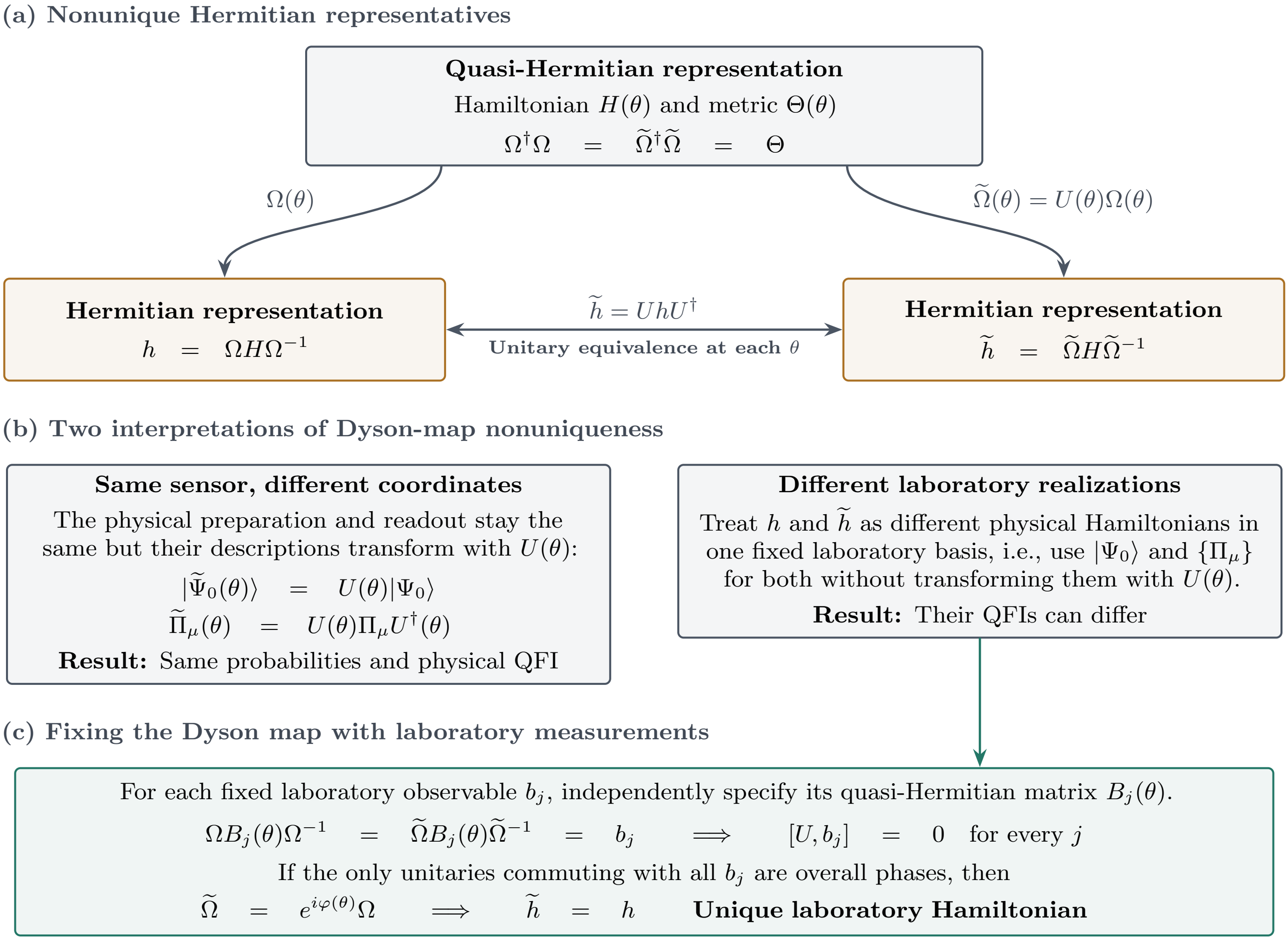

In the second interpretation of the Dyson-map ambiguity, two different Dyson maps $\Omega$ and $\widetilde{\Omega}=U(\theta)\Omega$ which transform the quasi-Hermitian representation to two unitarily equivalent Hermitian representations are such that they define different laboratory realizations: the preparation $|\Psi_0\rangle$ and readout $\{\Pi_\mu\}$ are now held fixed instead of being transformed with $U(\theta)$. The relation $\widetilde{h}(\theta)=U(\theta)h(\theta)U^\dagger(\theta)$ guarantees identical energy levels at each value of $\theta$, but it does not guarantee that the two laboratory Hamiltonians change in the same way when $\theta$ changes, since it straightforwardly follows that
\begin{equation}
\partial_\theta\widetilde h
=
U\left[
\partial_\theta h+
\bigl[U^\dagger(\partial_\theta U),h\bigr]
\right]U^\dagger ,
\label{unitary_lab_response}
\end{equation}
where the commutator describes a change in the Hamiltonian relative to the fixed laboratory preparation $|\Psi_0\rangle$ and readout $\{\Pi_\mu\}$, which are not themselves transformed. This change enters the local generator in Eq. (\ref{local_generator}) and can therefore change the optimized QFI in Eq. (\ref{optimized_qfi}), even though the energy levels remain identical for $h$ and $\widetilde{h}$. So in the second interpretation, the Dyson maps $\Omega$ and $\widetilde{\Omega}=U(\theta)\Omega$ specify two different laboratory realizations of the quasi-Hermitian sensor described by $H(\theta)$ and $\Theta(\theta)$. Their physical Hamiltonians $h=\Omega H\Omega^{-1}$ and $\widetilde h=\widetilde{\Omega}H\widetilde{\Omega}^{-1}$ act on the fixed laboratory input state $|\Psi_0\rangle$, with the measurement settings $\{\Pi_\mu\}$ held fixed as $\theta$ varies, so their different responses to the parameter can yield inequivalent QFIs. The nonuniqueness of Hermitian laboratory representations and the two inequivalent interpretations of the Dyson-map ambiguity have been summarized in Fig. \ref{fig2}(a,b). 

\subsection{Fixed versus parameter-dependent measurements}
\label{subsec_fixed_vs_moving_readouts}

The unitary Dyson-map freedom in Eq. (\ref{dyson_unitary_freedom}) also governs how a prescribed family of quasi-Hermitian measurement operators is interpreted in the laboratory, even after the metric $\Theta(\theta)$ has been fixed. Returning to the energy projectors $M_n(\theta)=|\psi_n(\theta)\rangle\langle\phi_n(\theta)|$ in Eq. (\ref{energy_measurement_projectors}), for a fixed quasi-Hermitian state $|\psi(\theta)\rangle$ (as in Sec. \ref{subsec_metrological_metric_ambiguity}), two Dyson maps $\Omega(\theta)$ and $\widetilde{\Omega}(\theta)=U(\theta)\Omega(\theta)$ associated with the same metric yield the same outcome probabilities in Eq. (\ref{metric_energy_probabilities}) and the same classical Fisher information in Eq. (\ref{metric_fisher_decomposition}). Nevertheless, their laboratory representations $\Pi_n(\theta)=\Omega(\theta)M_n(\theta)\Omega^{-1}(\theta)$ and $\widetilde{\Pi}_n(\theta)=U(\theta)\Pi_n(\theta)U^\dagger(\theta)$ transform with different parameter derivatives, made explicit as
\begin{equation}
\partial_\theta\widetilde{\Pi}_n
=
U\left(
\partial_\theta\Pi_n+
\bigl[U^\dagger(\partial_\theta U),\Pi_n\bigr]
\right)U^\dagger,
\label{unitary_projector_response}
\end{equation}
in direct analogy with Eq. (\ref{unitary_lab_response}). Consequently, the metric weights $\{w_n(\theta)\}$ by themselves do not determine whether $M_n(\theta)$ represents a fixed laboratory POVM ($\partial_\theta\Pi_n=0$) or a parameter-dependent one ($\partial_\theta\Pi_n\neq0$), since this also depends on the Dyson map and the connection.\footnote{If instead the laboratory preparation $|\Psi_0\rangle$ is held fixed across the two realizations, as in the second interpretation of Sec. \ref{subsec_dyson_interpretations}, then $|\psi_0(\theta)\rangle=\Omega^{-1}(\theta)|\Psi_0\rangle$ changes under $\Omega\mapsto U\Omega$, so the energy-measurement probabilities and their classical Fisher information generally differ as well.}

\vspace{2mm}

A careful discussion is now in order. At first sight, Eqs. (\ref{metric_energy_probabilities})-(\ref{metric_fisher_decomposition}) may look like the statistics of an ordinary, fixed laboratory measurement. A closer look shows why this can be misleading. The energy projectors $M_n(\theta)=|\psi_n(\theta)\rangle\langle\phi_n(\theta)|$ in Eq. (\ref{energy_measurement_projectors}) are defined separately at each value of $\theta$. Mapped to the laboratory Hilbert space via Eq. (\ref{hermitian_representation}), they become $\Pi_n(\theta)=\Omega(\theta)M_n(\theta)\Omega^{-1}(\theta)$, which project onto the instantaneous energy eigenstates of the laboratory Hamiltonian $h(\theta)=\Omega(\theta)H(\theta)\Omega^{-1}(\theta)$. Whenever those eigenstates rotate in the laboratory basis as $\theta$ changes, $\{\Pi_n(\theta)\}$ does not describe a fixed laboratory POVM, but rather a parameter-dependent POVM whose measurement basis varies with $\theta$. However, in the special case where the laboratory energy eigenbasis itself does not vary with $\theta$, it reduces to a fixed laboratory readout.

\vspace{2mm}

This distinction matters as soon as we differentiate the outcome probabilities to compute the classical Fisher information in Eq. (\ref{metric_classical_fisher}). Using Eqs. (\ref{dyson_map}), (\ref{hermitian_representation}), and (\ref{metric_measurement_probability}), the probabilities in Eq. (\ref{metric_energy_probabilities}) take the laboratory-frame form $p_n(\theta)=\langle\Psi(\theta)|\Pi_n(\theta)|\Psi(\theta)\rangle$ for the normalized laboratory state $|\Psi(\theta)\rangle$. Differentiating by the product rule gives
\begin{equation}
\partial_\theta p_n
=
\underbrace{2 \mathrm{Re}\langle\partial_\theta\Psi|\Pi_n|\Psi\rangle}_{\text{state response}}
+
\underbrace{\langle\Psi|(\partial_\theta\Pi_n)|\Psi\rangle}_{\text{readout response}},
\label{prob_derivative_split}
\end{equation}
so the probability sensitivity combines the physical change of the sensor state ($\partial_\theta|\Psi\rangle$) with any parameter dependence of the laboratory POVM, i.e., $\partial_\theta\Pi_n$. Eqs. (\ref{metric_energy_probabilities})-(\ref{metric_fisher_decomposition}) include both these contributions. By contrast, a fixed laboratory readout [Eqs. (\ref{metric_povm}) and (\ref{operational_probabilities})] keeps the laboratory POVM independent of $\theta$, for example, locked to the energy eigenbasis at a nominal operating point $\theta_0$, which defines the $\theta$-independent projector $\Pi_n^{\mathrm{fixed}}\equiv\Pi_n(\theta_0)$ satisfying $\partial_\theta\Pi_n^{\mathrm{fixed}}=0$. In that case, the readout-response term in Eq. (\ref{prob_derivative_split}) vanishes and the sensitivity comes solely from the state $|\Psi(\theta)\rangle$.

\vspace{2mm}

\begin{figure}[t!]
\centering
\begingroup
\definecolor{QHamber}{RGB}{170,112,35}
\definecolor{QHgreen}{RGB}{35,119,103}
\definecolor{QHslate}{RGB}{75,85,99}

\begin{tikzpicture}[
    x=1cm, y=1cm,
    font=\scriptsize,
    >=Stealth,
    line width=0.7pt,
    panelbox/.style={
        rounded corners=2pt,
        draw=QHslate!55,
        fill=QHslate!3
    },
    resbox/.style={
        rounded corners=2pt,
        align=center,
        text width=3.56cm,
        minimum height=1.78cm,
        inner sep=4pt,
        outer sep=0pt
    }
]

\node[font=\footnotesize\bfseries, text=QHgreen!80!black]
    at (-2.10, 2.02) {(a) Fixed readout};
\node[font=\footnotesize\bfseries, text=QHamber!85!black]
    at ( 2.10, 2.02) {(b) $\theta$-dependent readout};

\draw[panelbox] (-4.02, -0.85) rectangle (-0.18, 1.78);
\draw[panelbox] ( 0.18, -0.85) rectangle ( 4.02, 1.78);

\coordinate (O1) at (-3.26, -0.20);

\draw[->, QHgreen, line width=0.95pt] (O1) -- ++(0:1.72)
    node[anchor=north east, yshift=-1.5pt, text=QHgreen!80!black]
    {$\Pi_1^{\mathrm{fixed}}$};
\draw[->, QHgreen, line width=0.95pt] (O1) -- ++(90:1.42)
    node[anchor=south, yshift=0.5pt, text=QHgreen!80!black]
    {$\Pi_2^{\mathrm{fixed}}$};

\draw[->, QHslate, dashed, line width=0.8pt] (O1) -- ++(40:1.36)
    node[anchor=west, xshift=1pt, text=QHslate!90!black]
    {$|\Psi(\theta_0)\rangle$};
\draw[->, QHslate, line width=0.9pt] (O1) -- ++(70:1.36)
    node[anchor=west, xshift=1pt, yshift=1pt, text=QHslate!90!black]
    {$|\Psi(\theta)\rangle$};
\draw[->, QHslate, line width=0.65pt]
    (O1) ++(40:0.92) arc (40:70:0.92);

\node[anchor=north east, text=QHgreen!80!black, inner sep=1pt]
    at (-0.28, 1.68) {$\partial_\theta\Pi_n^{\mathrm{fixed}}=0$};

\coordinate (O2) at (1.08, -0.20);

\draw[->, QHamber!60, dashed, line width=0.75pt] (O2) -- ++(0:1.72)
    node[anchor=north east, yshift=-1.5pt, text=QHamber!75!black]
    {};
\draw[->, QHamber!60, dashed, line width=0.75pt] (O2) -- ++(90:1.25);

\draw[->, QHamber, line width=0.95pt] (O2) -- ++(16:1.70)
    node[anchor=west, xshift=1pt, yshift=-1pt, text=QHamber!85!black]
    {$\Pi_1(\theta)$};
\draw[->, QHamber, line width=0.95pt] (O2) -- ++(106:1.42)
    node[anchor=south, yshift=0.5pt, text=QHamber!85!black]
    {$\Pi_2(\theta)$};

\draw[->, QHamber, line width=0.65pt]
    (O2) ++(0:1.34) arc (0:16:1.34);
\draw[->, QHamber, line width=0.65pt]
    (O2) ++(90:0.95) arc (90:106:0.95);

\draw[->, QHslate, dashed, line width=0.8pt] (O2) -- ++(40:1.36)
    node[anchor=west, xshift=1pt, text=QHslate!90!black]
    {$|\Psi(\theta_0)\rangle$};
\draw[->, QHslate, line width=0.9pt] (O2) -- ++(70:1.36)
    node[anchor=west, xshift=1pt, yshift=1pt, text=QHslate!90!black]
    {$|\Psi(\theta)\rangle$};
\draw[->, QHslate, line width=0.65pt]
    (O2) ++(40:0.92) arc (40:70:0.92);

\node[anchor=north east, text=QHamber!85!black, inner sep=1pt]
    at (3.92, 1.68) {$\partial_\theta\Pi_n\neq 0$};

\draw[->, QHgreen, line width=0.85pt] (-2.10, -0.85) -- (-2.10, -1.95);
\draw[->, QHamber, line width=0.85pt] ( 2.10, -0.85) -- ( 2.10, -1.95);

\node[align=center, text=QHslate!90!black, inner sep=1pt]
    at (0, -1.40)
    {$\Omega^{-1}(\theta)(\cdot)\Omega(\theta)$\\[1pt]
     quasi-Hermitian representation};

\node[resbox, draw=QHgreen, fill=QHgreen!7, anchor=north] (fixedbox)
    at (-2.10, -1.95)
{
    
    {With $\Omega = \Omega(\theta)$}, \\
    $M_n^{\mathrm{fixed}}(\theta)=\Omega^{-1}\Pi_n^{\mathrm{fixed}}\Omega$\\[7pt]
    $\mathcal{F}_{\mathrm{cl}}$ from state response only, giving
    $\mathcal{F}_{\mathrm{cl}}(\theta)\le\mathcal{F}_Q[\Psi]$
};

\node[resbox, draw=QHamber, fill=QHamber!7, anchor=north] (movingbox)
    at ( 2.10, -1.95)
{
    
    {With $\Omega = \Omega(\theta)$}, \\ $M_n(\theta)=\Omega^{-1}\Pi_n(\theta)\Omega$\\[7pt]
    $\langle\Psi|(\partial_\theta\Pi_n)|\Psi\rangle$ also contributes to $\mathcal{F}_{\mathrm{cl}}$, so
    $\mathcal{F}_{\mathrm{cl}}(\theta)$ can exceed $\mathcal{F}_Q[\Psi]$
};

\end{tikzpicture}
\endgroup

\caption{Fixed laboratory readout vs.  $\theta$-dependent readout in the laboratory Hilbert space (top) and the quasi-Hermitian representation (bottom). Both the panels depict the normalized laboratory state change $|\Psi(\theta_0)\rangle\to|\Psi(\theta)\rangle$. (a) A fixed laboratory readout [Eqs. (\ref{metric_povm}) and (\ref{operational_probabilities})] keeps the projectors locked to the constant operators $\Pi_n^{\mathrm{fixed}}\equiv\Pi_n(\theta_0)$ (green axes, $\partial_\theta\Pi_n^{\mathrm{fixed}}=0$), so the readout-response term in Eq. (\ref{prob_derivative_split}) vanishes and the classical Fisher information obeys $\mathcal{F}_{\mathrm{cl}}(\theta)\le\mathcal{F}_Q[\Psi]$. (b) The instantaneous energy projectors $\Pi_n(\theta)$ corresponding to Eq. (\ref{energy_measurement_projectors}) generally rotate away from their reference orientation $\Pi_n(\theta_0)$ (dashed amber axes) to $\Pi_n(\theta)$ (solid amber axes), adding $\langle\Psi|(\partial_\theta\Pi_n)|\Psi\rangle$ to Eq. (\ref{prob_derivative_split}) so that Eq. (\ref{metric_fisher_decomposition}) can exceed $\mathcal{F}_Q[\Psi]$.}
\label{fig3}
\end{figure}
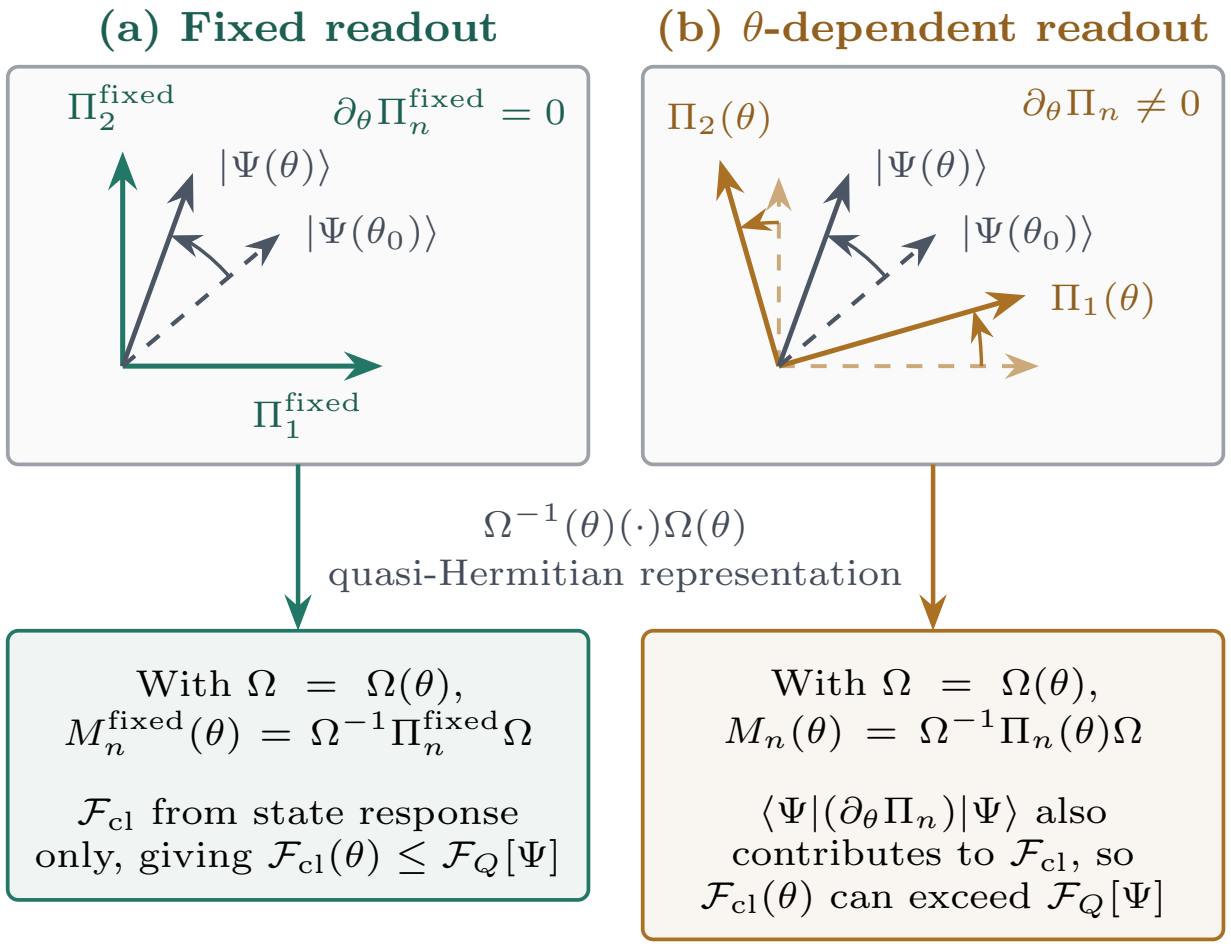

In the quasi-Hermitian representation, the two measurement protocols read
\begin{equation}
\begin{aligned}
M_n^{\mathrm{fixed}}(\theta)
&= \Omega^{-1}(\theta) \Pi_n^{\mathrm{fixed}} \Omega(\theta)
\qquad\bigl(\Pi_n^{\mathrm{fixed}}\equiv\Pi_n(\theta_0)\bigr),\\
M_n(\theta)
&= \Omega^{-1}(\theta) \Pi_n(\theta) \Omega(\theta).
\end{aligned}
\label{fixed_vs_energy_projectors}
\end{equation}
This gives rise to an interpretational subtlety, illustrated in Fig. \ref{fig3}: both $M_n^{\mathrm{fixed}}(\theta)$ and $M_n(\theta)$ coincide at $\theta=\theta_0$, but the $\theta$-dependence of either matrix does not by itself show whether the laboratory POVM depends on $\theta$. In particular, any variation of $M_n^{\mathrm{fixed}}(\theta)$ arises solely from representing the fixed projector $\Pi_n^{\mathrm{fixed}}$ through $\Omega(\theta)$. The operator $M_n(\theta)$ represents the instantaneous energy measurement, coinciding with $M_n^{\mathrm{fixed}}(\theta)$ throughout the interval if $\partial_\theta\Pi_n=0$, but otherwise representing a parameter-dependent laboratory POVM.

\vspace{2mm}

This explains a potentially surprising feature of Eq. (\ref{metric_fisher_decomposition}), i.e., whenever $\partial_\theta\Pi_n\neq 0$, the readout-response term in Eq. (\ref{prob_derivative_split}) can make the classical Fisher information exceed the state QFI $\mathcal{F}_Q[\Psi]$ \cite{Seveso_2017}. One must carefully note that the bound $\mathcal{F}_{\mathrm{cl}}(\theta)\leq\mathcal{F}_Q[\Psi]$ of Sec. \ref{subsec_covariant_qfi} [cf. Eq. (\ref{covariant_hermitian_qfi_equivalence})] applies to fixed laboratory POVMs ($\partial_\theta\Pi_\mu=0$) and quantifies the parameter information encoded in the state $|\Psi(\theta)\rangle$. In contrast, even if $|\Psi\rangle$ were completely independent of $\theta$ (giving $\mathcal{F}_Q[\Psi]=0$), a $\theta$-dependent projector $\Pi_n(\theta)$ generally produces $\theta$-dependent probabilities in Eq. (\ref{prob_derivative_split}) and a nonzero $\mathcal{F}_{\mathrm{cl}}(\theta)$.\footnote{Operationally, realizing a parameter-dependent POVM ($\partial_\theta\Pi_n\neq0$) does not imply that an apparatus must be actively repositioned using the unknown $\theta$. A physically fixed apparatus can implement a $\theta$-dependent energy readout if its interaction with the sensor depends on $\theta$ \cite{Seveso_2017}. Even so, attributing the additional readout-response contribution to the protocol requires a specified physical mechanism by which $\theta$ enters the measurement.} So in this parameter-dependent case, Eq. (\ref{metric_fisher_decomposition}) is not the Fisher information of a fixed laboratory POVM, whereas when $\partial_\theta\Pi_n=0$ it is. Even when the physical metric $\Theta(\theta)$ has been determined as in Sec. \ref{sec_metric_calibration}, additional information about the apparatus is therefore required to identify which quasi-Hermitian operators represent fixed laboratory measurements as $\theta$ is allowed to vary.

\subsection{Determination of the connection}
\label{subsec_connection_calibration}

To constrain the freedom in Eq. (\ref{connection_under_unitary}), we require information about which operators represent the same physical observables at different values of the unknown parameter. Suppose that independently characterized quasi-Hermitian observables $\{B_j(\theta)\}$ represent fixed Hermitian laboratory observables $\{b_j\}$, so that
\begin{equation}
b_j=\Omega(\theta)B_j(\theta)\Omega^{-1}(\theta),
\qquad
\partial_\theta b_j=0.
\label{fixed_lab_observables}
\end{equation}
The operator $b_j$ describes the measurement in the laboratory, i.e., a Hermitian representation, while the matrix $B_j(\theta)$ represents it in the quasi-Hermitian representation. We assume that the functions $B_j(\theta)$ are determined without presupposing a particular Dyson-map ansatz for $\Omega$, for example, from an independent readout model or from local calibration measurements at known values of $\theta$ (as illustrated operationally in Sec. \ref{subsec_nonreciprocal_sensor}). The matrices $B_j(\theta_0)$ identify the observables at the operating point and their slopes $\partial_\theta B_j(\theta_0)$ constrain the connection there (see below). Differentiating Eq. (\ref{fixed_lab_observables}) and using $\partial_\theta\Omega=\Omega\Gamma_\theta$ and $\partial_\theta\Omega^{-1}=-\Gamma_\theta\Omega^{-1}$, which follow from Eq. (\ref{metric_connection}), directly gives
\begin{equation}
0=\partial_\theta b_j
=
\Omega\left(
\partial_\theta B_j+[\Gamma_\theta,B_j]
\right)\Omega^{-1}.
\end{equation}
Since $\Omega$ is invertible, we obtain the following condition imposed by fixed, i.e., parameter-independent, laboratory observables:
\begin{equation}
\partial_\theta B_j+[\Gamma_\theta,B_j]=0
\qquad\text{for all }j,
\label{connection_calibration}
\end{equation}
which expresses the requirement that each $B_j(\theta)$ represent a fixed laboratory observable as $\theta$ is allowed to vary. Along with the metric-compatibility condition discussed in Sec. \ref{subsec_hermitian_representation}, it provides a set of real-linear constraints on the parameter-space
connection. Once a compatible connection is determined, the Dyson map can be reconstructed by integrating $\partial_\theta\Omega=\Omega\Gamma_\theta$ subject to a compatible initial identification at a reference
parameter value $\theta_0$. Eq. 
(\ref{connection_calibration}) then ensures that the laboratory identifications established at $\theta_0$ are preserved throughout the parameter interval.

\vspace{2mm}

Assuming that the specified operators $B_j(\theta)$ can all be mapped to their corresponding $b_j$ by a single Dyson map for the given metric, we now examine when this identification is unique. Suppose that two Dyson maps $\Omega$ and $\widetilde{\Omega}=U\Omega$, related through Eq. (\ref{dyson_unitary_freedom}), both satisfy Eq. (\ref{fixed_lab_observables}) for the prescribed operator pairs $(B_j(\theta),b_j)$. We must then have
\begin{equation}
b_j=\widetilde{\Omega}B_j\widetilde{\Omega}^{-1}
=U\Omega B_j\Omega^{-1}U^\dagger
=Ub_jU^\dagger,
\end{equation}
or, equivalently,
\begin{equation}
[U,b_j]=0
\qquad\text{for all }j.
\label{calibration_unitary_commutant}
\end{equation}
Thus, the remaining ambiguity consists precisely of unitary transformations that leave all the specified laboratory observables $b_j$ invariant. Since $U$ commutes with each $b_j$, every eigenspace of $U$ is invariant under all the $b_j$. If the family $\{b_j\}$ is irreducible, meaning it has no common proper nonzero invariant subspace, $U$ can have only one eigenspace. Since a unitary matrix is diagonalizable, one must have $U(\theta)=e^{i\varphi(\theta)}I$ and substituting this result into Eq. (\ref{connection_under_unitary}), we obtain
\begin{equation}
\widetilde{\Gamma}_\theta
=
\Gamma_\theta+i(\partial_\theta\varphi)I.
\label{connection_uniqueness}
\end{equation}
In this case, for a given quasi-Hermitian state family, the corresponding Hermitian states differ only by a possibly parameter-dependent global phase as $|\widetilde\Psi(\theta)\rangle=e^{i\varphi(\theta)}|\Psi(\theta)\rangle$. Such a phase does not affect pure-state QFI, so their QFIs, and hence the covariant QFIs in Eq. (\ref{covariant_hermitian_qfi_equivalence}) are identical \cite{Arkhipov_2026}. Similarly, relaxing the fixed overall metric normalization by a smooth rescaling $\Theta'(\theta)=K(\theta)\Theta(\theta)$ with $K(\theta)>0$ can be represented by $\Omega'=\sqrt{K}\Omega$, which shifts $\Gamma_\theta$ only by the real scalar term $(\partial_\theta K)/(2K)I$; this leaves Eq. (\ref{connection_calibration}), $h(\theta)$, the laboratory state $\Omega'|\psi'\rangle=\Omega|\psi\rangle$ for any correspondingly normalized state $|\psi'\rangle=K^{-1/2}|\psi\rangle$, and hence the covariant QFI invariant. 

\vspace{2mm}

Thus, provided a compatible laboratory identification exists for the given metric, the connection is uniquely determined up to an unobservable scalar phase contribution if and only if the set of fixed laboratory observables $\{b_j\}$ is irreducible.\footnote{On the other hand, if the laboratory observables possess a common nontrivial invariant subspace, the orthogonal projector $P$ onto that subspace commutes with all $b_j$, owing to their Hermiticity. In this situation, the unitary operator $U(\theta)=e^{if(\theta)P}$, with $f(\theta)$ an arbitrary smooth real function, satisfies Eq. (\ref{calibration_unitary_commutant}) but generates a contribution $i(\partial_\theta f)\Omega^{-1}P\Omega$ to the connection in Eq. (\ref{connection_under_unitary}), which is not proportional to the identity wherever $\partial_\theta f\neq0$. This ambiguity persists even if the Dyson maps are required to coincide at a reference parameter value $\theta_0$, since one may choose $f(\theta_0)=0$.} Notably, prescribing the explicit constant matrices $b_j$ serves only to fix the $\theta$-independent laboratory basis, i.e., if one requires solely that $\Omega$ and $\widetilde{\Omega}=U\Omega$ map an irreducible family $\{B_j(\theta)\}$ to $\theta$-independent laboratory operators $b_j=\Omega B_j\Omega^{-1}$ and $\widetilde{b}_j=\widetilde{\Omega}B_j\widetilde{\Omega}^{-1}$ ($\partial_\theta b_j=\partial_\theta\widetilde{b}_j=0$), subtracting Eq. (\ref{connection_calibration}) for $\widetilde{\Gamma}_\theta$ and $\Gamma_\theta$ and using Eq. (\ref{connection_under_unitary}) yields $[U^\dagger(\partial_\theta U),b_j]=0$ for all $j$. Since $-iU^\dagger(\partial_\theta U)$ is Hermitian, irreducibility implies $U^\dagger(\partial_\theta U)=i(\partial_\theta\varphi)I$, which still fixes the connection up to Eq. (\ref{connection_uniqueness}) and leaves $U(\theta)=e^{i\varphi(\theta)}U_0$ free only up to a $\theta$-independent unitary basis rotation $U_0$ that leaves the QFI unchanged. Further, while irreducibility guarantees the uniqueness of the QFI for a specified sensing protocol, it is not a necessary condition, since certain residual connection ambiguities may leave the QFI of particular state families unaffected.

\vspace{2mm}

In contrast to the metric-determination procedure of Sec. \ref{sec_metric_calibration}, the Hamiltonian cannot generally be included among the fixed laboratory observables $\{b_j\}$, since its physical laboratory representation is intended to respond to the unknown parameter $\theta$. One should note that although a compatible irreducible set of independently known $\{B_j(\theta)\}$ would by itself determine $\Theta(\theta)$ up to normalization through $B_j^\dagger\Theta=\Theta B_j$, fixing the metric first as in Fig. \ref{fig1} allows $H(\theta)$ to participate in constraining $\Theta(\theta)$ with fewer auxiliary observables and restricts the admissible quasi-Hermitian form of the remaining calibration observables. The removal of Dyson-map ambiguity is summarized in Fig. \ref{fig2}(c). We next instantiate this ambiguity removal with a simple example.

\subsection{Application to nonreciprocal two-level sensors}
\label{subsec_nonreciprocal_sensor}

\subsubsection{Freedom left by the population measurement}
We return to the nonreciprocal two-level sensors introduced in Sec. \ref{subsec_nonreciprocal_metric_calibration}. Let us recall that the physical requirement that the population imbalance $A_z$ be an observable of the sensor uniquely determines the metric in
Eq. (\ref{arkhipov_metric}), up to normalization. We now examine whether this information also suffices
to determine the parameter-space connection and hence the attainable estimation precision. We suppose that the population observable in Eq. (\ref{nonreciprocal_population_observable}) represents the fixed laboratory observable $\sigma_z$. The diagonal Dyson map $\Omega_0=\mathrm{diag}(1,q)$, with $q(\theta)=\sqrt{a(\theta)/b(\theta)}$, is compatible with this identification. However, since unitary rotations generated by $\sigma_z$ leave this observable invariant, the family of Dyson maps
\begin{equation}
\Omega_\kappa(\theta)
=
e^{-i\beta(\theta)\sigma_z/2}
\begin{pmatrix}
1 & 0\\
0 & q
\end{pmatrix},
\qquad
\beta(\theta)=\kappa(\theta-\theta_0),
\label{nonreciprocal_dyson_family}
\end{equation}
is consistent with the laboratory $\sigma_z$ measurement for every real $\kappa$, where $\theta_0$ is a known reference parameter value. It is easy to check that all members of Eq. (\ref{nonreciprocal_dyson_family}) satisfy $\Omega_\kappa^\dagger\Omega_\kappa=\Theta$ and $\Omega_\kappa A_z\Omega_\kappa^{-1}=\sigma_z$, while coinciding at $\theta=\theta_0$. Nevertheless, using Eq. (\ref{metric_connection}), we obtain the distinct $\kappa$-dependent parameter-space connections
\begin{equation}
\Gamma_\theta^{(\kappa)}
=
\begin{pmatrix}
-i\kappa/2 & 0\\
0 & (\partial_\theta q)/q+i\kappa/2
\end{pmatrix}.
\label{nonreciprocal_connection_family}
\end{equation}
Thus, although knowing the operator for the population measurement fixes the metric up to normalization, it leaves a freedom in the identification of physical states at different parameter values because of Dyson-map ambiguity. Let us just remark that while more generally $\beta(\theta)$ can be an arbitrary smooth function vanishing at $\theta_0$, for simplicity, we restrict ourselves to the linear dependence made explicit in Eq. (\ref{nonreciprocal_dyson_family}).

\subsubsection{Optimized quantum Fisher information}
We now examine the metrological consequences of this remaining ambiguity. We construct the laboratory Hamiltonian associated with Eqs. (\ref{nonreciprocal_sensor}) and
(\ref{nonreciprocal_dyson_family}) using Eq. (\ref{hermitian_representation}), obtaining the Hermitian representatives
\begin{equation}
h_\kappa(\theta)
=
E(\theta)\left[
\cos\beta(\theta) \sigma_x+
\sin\beta(\theta) \sigma_y
\right],
\label{rotating_physical_hamiltonian}
\end{equation}
where $E(\theta)=\sqrt{a(\theta)b(\theta)}$. Eq. (\ref{rotating_physical_hamiltonian}) reveals the physical distinction between the different laboratory realizations of the sensor. Especially, for $\kappa=0$ (recovering the examples of \cite{Arkhipov_2026}), the unknown parameter changes only the magnitude of the effective field acting on the two-level system, while for $\kappa\neq0$, it additionally changes the orientation of this field in the $xy$-plane relative to the fixed laboratory axes, thereby providing a further mechanism for parameter encoding. Importantly, all these realizations possess identical energy spectra throughout the parameter interval and identical laboratory Hamiltonians at $\theta=\theta_0$, although their responses to variations of $\theta$ generally differ, since
\begin{equation}
\begin{aligned}
\partial_\theta h_\kappa &= \partial_\theta E(\theta) \left[
\cos\beta(\theta) \sigma_x+
\sin\beta(\theta) \sigma_y
\right] \\
&+\kappa E(\theta) [-\sin \beta(\theta)\sigma_x + \cos \beta(\theta) \sigma_y],
\end{aligned}
\label{nonreciprocal_h_derivative}
\end{equation}
where we used $\beta(\theta)=\kappa(\theta-\theta_0)$, as given in Eq. (\ref{nonreciprocal_dyson_family}). The field geometry in Eq. (\ref{rotating_physical_hamiltonian}) directly determines how the quasi-Hermitian energy projectors $M_\pm(\theta)=|\psi_\pm(\theta)\rangle\langle\phi_\pm(\theta)|$ behave as laboratory measurements in the sense of Sec. \ref{subsec_fixed_vs_moving_readouts}. From Eqs. (\ref{nonreciprocal_biorthogonal_eigenvectors}) and (\ref{nonreciprocal_dyson_family}), the projectors $M_\pm(\theta)=\frac{1}{2}\bigl[I\pm\bigl(q\sigma_+ + q^{-1}\sigma_-\bigr)\bigr]$, where $\sigma_\pm=(\sigma_x\pm i\sigma_y)/2$, map into the laboratory frame as
\begin{equation}
\begin{aligned}
\Pi_{\pm,\kappa}(\theta)
&=\Omega_\kappa(\theta)M_\pm(\theta)\Omega_\kappa^{-1}(\theta)\\
&=\frac{1}{2}\Bigl[I\pm\bigl(\cos\beta(\theta) \sigma_x+\sin\beta(\theta) \sigma_y\bigr)\Bigr].
\end{aligned}
\label{nonreciprocal_energy_projectors}
\end{equation}
As we discussed in Sec. \ref{subsec_fixed_vs_moving_readouts}, instantaneous energy projectors generally represent a parameter-dependent laboratory POVM whenever $\partial_\theta\Pi_{\pm,\kappa}(\theta)\neq0$. In this example, this is precisely what happens for any $\kappa\neq 0$, where $\Pi_{\pm,\kappa}(\theta)$ rotates in the $xy$-plane at the rate $\kappa$ [cf. Eq. (\ref{unitary_projector_response}) and Fig. \ref{fig3}(b)]. The choice $\kappa=0$, however, is a special case in which the effective field in Eq. (\ref{rotating_physical_hamiltonian}) stays aligned with the laboratory $x$-axis, so $\Pi_{\pm,0}(\theta)=(I\pm\sigma_x)/2$ is $\theta$-independent ($\partial_\theta\Pi_{\pm,0}(\theta)=0$) and $M_\pm(\theta)=M_\pm^{\mathrm{fixed}}(\theta)$ realizes the fixed readout of Eq. (\ref{fixed_vs_energy_projectors}) and Fig. \ref{fig3}(a). For a $\theta$-dependent metric such as $\Theta_{\mathrm{add}}(\theta)$ in Eq. (\ref{additive_sensor_metric}), $M_\pm(\theta)$ still depends explicitly on $\theta$ through $q(\theta)$ at $\kappa=0$, yet that dependence comes solely from the Dyson map $\Omega_0(\theta)$ and not from any parameter dependence of the laboratory POVM.

\vspace{2mm}

We now use Eq. (\ref{covariant_hermitian_qfi_equivalence}) to evaluate the covariant QFI from the evolution generated by Eq. (\ref{rotating_physical_hamiltonian}). Introducing the unit vector $\boldsymbol n=(\cos\beta,\sin\beta,0)$, the evolution operator is
\begin{equation}
U_\kappa(\theta,t)
=
\cos(Et)I-i\sin(Et) 
\boldsymbol n\cdot\boldsymbol\sigma.
\label{two_level_evolution_operator}
\end{equation}
As in Sec. \ref{subsec_hamiltonian_parameter_encoding}, we consider a parameter-independent laboratory preparation $|\Psi_0\rangle$, which is written in the quasi-Hermitian representation as $|\psi_{0,\kappa}(\theta)\rangle =\Omega_\kappa^{-1}(\theta)|\Psi_0\rangle$. The local generator in Eq. (\ref{local_generator}) is now $G_\kappa=iU_\kappa^\dagger\partial_\theta U_\kappa$. Since $G_\kappa$ is a traceless Hermitian two-dimensional operator, Eq. (\ref{optimized_qfi}) gives $\mathcal{F}_{\mathrm{cov}}^{\max}=2\mathrm{Tr}(G_\kappa^2)$. Differentiating Eq. (\ref{two_level_evolution_operator}) and using $\boldsymbol n\cdot\partial_\theta\boldsymbol n=0$
and $|\partial_\theta\boldsymbol n|^2=\kappa^2$, we find
\begin{align}
\mathrm{Tr}(G_\kappa^2)
&=
\mathrm{Tr}\left[
(\partial_\theta U_\kappa^\dagger)
(\partial_\theta U_\kappa)
\right]
\nonumber\\
&=
2t^2(\partial_\theta E)^2+
2\kappa^2\sin^2(Et).
\label{two_level_generator_norm}
\end{align}
The optimized covariant QFI is consequently
\begin{equation}
\mathcal{F}_{\mathrm{cov}}^{\max}
=
4t^2(\partial_\theta E)^2+
4\kappa^2\sin^2(Et).
\label{explicit_generalized_nonreciprocal_qfi}
\end{equation}
The two contributions in Eq. (\ref{explicit_generalized_nonreciprocal_qfi}) have distinct physical origins. The first is determined entirely by the response of the energy eigenvalues to the unknown parameter, whereas the second arises from the parameter-dependent orientation, i.e., the $\kappa$-dependence of the effective field in Eq. (\ref{rotating_physical_hamiltonian}). The latter contribution is not determined by either the spectrum or the physical metric of the sensor and reflects precisely the Dyson-map ambiguity. 

\vspace{2mm}

Let us now specialize Eq. (\ref{explicit_generalized_nonreciprocal_qfi}) to the two parameter encodings considered in \cite{Arkhipov_2026}. For the multiplicative encoding $a=\theta\delta^{-1}$ and $b=\theta\delta$, we have $E=\theta$ for $\theta>0$, yielding
\begin{equation}
\mathcal{F}_{\mathrm{cov,mult}}^{\max}
=
4t^2+4\kappa^2\sin^2(\theta t),
\label{multiplicative_sensor_qfi}
\end{equation}
while for the additive encoding $a=\delta^{-1}+\theta$
and $b=\delta+\theta$, we have $\partial_\theta E=(a+b)/(2\sqrt{ab})$, and hence
\begin{equation}
\begin{aligned}
\mathcal{F}_{\mathrm{cov,add}}^{\max}&=
\frac{(\delta^2+2\theta\delta+1)^2t^2}
{\delta(\delta+\theta)(1+\delta\theta)}\\
&+
4\kappa^2
\sin^2\left[t\sqrt{(\delta^{-1}+\theta)(\delta+\theta)}\right].
\end{aligned}
\label{additive_sensor_qfi}
\end{equation}
For $\kappa=0$, Eq. (\ref{nonreciprocal_h_derivative}) gives
$\partial_\theta h_0=(\partial_\theta E)\sigma_x$, which commutes with $h_0=E(\theta)\sigma_x$ from Eq. (\ref{rotating_physical_hamiltonian}), so Eq. (\ref{local_generator}) gives $G_0(t)=t(\partial_\theta E)\sigma_x$ and Eq. (\ref{optimized_qfi}) gives $\mathcal{F}_{\mathrm{cov}}^{\max}=4t^2(\partial_\theta E)^2$.

\vspace{2mm}

The multiplicative case is particularly revealing. While its metric $\Theta_{\mathrm{mult}}$ in Eq. (\ref{multiplicative_sensor_metric}) does not depend on $\theta$, its optimized QFI in Eq. (\ref{multiplicative_sensor_qfi}) depends on $\kappa$. At fixed $\theta$ and $t$ with $\sin[E(\theta)t]\neq0$, increasing $|\kappa|$ can make the QFI arbitrarily large, even though $H(\theta)$ and $\Theta(\theta)$ are unchanged, $A_z$ still represents the laboratory population measurement $\sigma_z$, and no EP or metric singularity is approached. 

\subsubsection{Population and relative-phase measurements}
The physical distinction between different laboratory realizations can also be demonstrated without optimizing the initial state or the laboratory measurement. Let us consider the initial population state $|0\rangle$, where $\sigma_z|0\rangle=|0\rangle$. The evolution operator in Eq. (\ref{two_level_evolution_operator}) gives the evolved state
\begin{equation}
|\Psi_\kappa(\theta,t)\rangle
=
\cos(Et)|0\rangle
-ie^{i\beta}\sin(Et)|1\rangle,
\label{nonreciprocal_population_evolution}
\end{equation}
on which a population measurement yields the probabilities $p_0=\cos^2(Et)$ and $p_1=\sin^2(Et)$, which are independent of $\kappa$. Substitution into Eq. (\ref{metric_classical_fisher}) gives, at the operating points where both the probabilities are nonzero, the result $\mathcal{F}_z(\theta,t) = 4t^2(\partial_\theta E)^2$, i.e., for this preparation, the population measurement is sensitive only to the spectral response $\partial_\theta E$. However, Eq. (\ref{nonreciprocal_population_evolution}) reveals that the additional parameter dependence associated with $\kappa$ is encoded in the relative phase between the two population states. To access this phase dependence, we consider a measurement of the fixed laboratory observable $\sigma_x$. The corresponding probabilities obtained
from Eq. (\ref{nonreciprocal_population_evolution}) are $p_\pm^{(x)}=[1\pm\sin(2Et)\sin\beta]/2$. At the reference operating point $\theta=\theta_0$ where $\beta=0$, we have $p_\pm^{(x)}=1/2$ and
$\partial_\theta p_\pm^{(x)}
=\pm(\kappa/2)\sin[2E(\theta_0)t]$.
Using Eq. (\ref{metric_classical_fisher}), we
therefore obtain
\begin{equation}
\mathcal{F}_x(\theta_0,t)
=
\kappa^2\sin^2[2E(\theta_0)t],
\label{nonreciprocal_transverse_fisher}
\end{equation}
which, along with the result $\mathcal{F}_z(\theta,t) = 4t^2(\partial_\theta E)^2$ illustrates how the population measurement probes changes in $E(\theta)$ and how the $\sigma_x$ measurement probes changes in the relative phase at $\theta_0$. In particular, the latter measurement reveals that even for identical laboratory preparations and readout operations, different admissible realizations of a given quasi-Hermitian Hamiltonian can exhibit different responses to variations of the unknown parameter. For the input $|0\rangle$, the state QFI is $4t^2(\partial_\theta E)^2+\kappa^2\sin^2(2Et)$. When both the populations are nonzero, the population measurement saturates the QFI only for $\kappa=0$, recovering the result of \cite{Arkhipov_2026}.

\subsubsection{Fixing the connection using phase information}
We now use the general framework of Sec. \ref{subsec_connection_calibration} to remove the remaining ambiguity in $\kappa$ and fix the parameter-space connection uniquely. As the preceding calculation demonstrates, for the input $|0\rangle$, the population observable $\sigma_z$ cannot detect $\kappa$ because $\kappa$ enters only the relative phase between $|0\rangle$ and $|1\rangle$. To resolve this freedom, we require a second fixed laboratory observable that probes this relative phase and forms an irreducible set together with $\sigma_z$. The fixed laboratory observable $\sigma_x$ fulfills both the requirements, since its eigenstates $(|0\rangle\pm|1\rangle)/\sqrt{2}$ have equal populations and differ solely by their relative phase, which is why the $\sigma_x$ readout in Eq. (\ref{nonreciprocal_transverse_fisher}) is directly sensitive to $\kappa$. In what follows, we first determine the general form of the quasi-Hermitian operator $A_x(\theta)$ representing $\sigma_x$, next show how its undetermined phase dependence can be calibrated operationally at known values of $\theta$ near $\theta_0$, and finally impose Eq. (\ref{fixed_lab_observables}) to fix $\kappa$ and the full connection.

\vspace{2mm}

Because $A_x(\theta)$ represents $\sigma_x$ in the metric Hilbert space with $A_z$ representing $\sigma_z$, it must satisfy the algebraic conditions $\{A_x,A_z\}=0$, $A_x^2=I$, and $A_x^\dagger\Theta=\Theta A_x$. With $\Theta$ given by Eq. (\ref{arkhipov_metric}), these relations fix $A_x(\theta)$ up to a single smooth real phase $\beta_{\mathrm{cal}}(\theta)$. Restricting to the linear local dependence matching Eq. (\ref{nonreciprocal_dyson_family}), we write
\begin{equation}
A_x(\theta)
=
\begin{pmatrix}
0 & q e^{i\beta_{\mathrm{cal}}}\\
q^{-1}e^{-i\beta_{\mathrm{cal}}} & 0
\end{pmatrix},
\qquad
\beta_{\mathrm{cal}}(\theta)
=\kappa_{\mathrm{cal}}(\theta-\theta_0),
\label{nonreciprocal_calibration_observables}
\end{equation}
where $\kappa_{\mathrm{cal}}=\left.\partial_\theta\beta_{\mathrm{cal}}\right|_{\theta_0}$ is the local phase slope per unit change in $\theta$. Setting $\beta_{\mathrm{cal}}(\theta_0)=0$ ensures that under Eq. (\ref{nonreciprocal_dyson_family}), $A_x(\theta_0)$ represents $\sigma_x$ at the reference point where $h_\kappa(\theta_0)=E(\theta_0)\sigma_x$.

\vspace{2mm}

To determine $\kappa_{\mathrm{cal}}$ operationally, we prepare the population state $|0\rangle$ and evolve it under the nonreciprocal Hamiltonian $H(\theta)$ in Eq. (\ref{nonreciprocal_sensor}) for an interrogation time $t$, yielding the normalized quasi-Hermitian state
\begin{equation}
|\psi(\theta,t)\rangle = e^{-iH(\theta)t}|0\rangle = \cos(Et)|0\rangle - i q^{-1}\sin(Et)|1\rangle.
\label{calibration_evolved_state}
\end{equation}
Evaluating the expectation value of $A_x(\theta)$ in Eq. (\ref{nonreciprocal_calibration_observables}) with respect to the physical metric $\Theta$ in Eq. (\ref{arkhipov_metric}) gives the outcome difference for the fixed laboratory $\sigma_x$ readout as
\begin{equation}
\langle\psi(\theta,t)|\Theta A_x(\theta)|\psi(\theta,t)\rangle
= p_+^{(x)} - p_-^{(x)}
= \sin(2Et)\sin\beta_{\mathrm{cal}}(\theta).
\label{calibration_expectation}
\end{equation}
Thus, differentiating Eq. (\ref{calibration_expectation}) at $\theta=\theta_0$ (where $\beta_{\mathrm{cal}}(\theta_0)=0$) yields $\kappa_{\mathrm{cal}}\sin[2E(\theta_0)t]$, which equals $\kappa_{\mathrm{cal}}$ directly at the interrogation time $t=\pi/[4E(\theta_0)]$. Measuring this slope at known values of $\theta$ near $\theta_0$ thus serves as a local calibration step that experimentally identifies the relative phase rotation between the fixed laboratory $x$-axis and the quasi-Hermitian basis in which $H(\theta)$ takes the form in Eq. (\ref{nonreciprocal_sensor}) with real off-diagonal entries $a,b>0$, without presupposing a Dyson-map ansatz. As shown next, this calibration fixes the connection and thereby predicts the local estimation precision at $\theta_0$ for arbitrary parameter-independent laboratory preparations and readouts.

\vspace{2mm}

Substituting Eqs. (\ref{nonreciprocal_dyson_family})
and (\ref{nonreciprocal_calibration_observables}) into the laboratory-identification condition in Eq. (\ref{fixed_lab_observables}), we obtain
\begin{equation}
\Omega_\kappa A_x\Omega_\kappa^{-1}
=
\begin{pmatrix}
0 & e^{i(\beta_{\mathrm{cal}}-\beta)}\\
e^{-i(\beta_{\mathrm{cal}}-\beta)} & 0
\end{pmatrix}.
\label{nonreciprocal_transverse_calibration}
\end{equation}
Requiring the right-hand side of Eq. (\ref{nonreciprocal_transverse_calibration}) to coincide with $\sigma_x$ throughout the parameter interval yields $\kappa=\kappa_{\mathrm{cal}}$. The observable $A_x$ therefore determines the previously undetermined parameter entering the connection in Eq. (\ref{nonreciprocal_connection_family}). Furthermore, since the fixed laboratory observables $\sigma_z$ and $\sigma_x$ constitute an irreducible family, the uniqueness criterion of Sec. \ref{subsec_connection_calibration} ensures that the connection is determined beyond the particular family in Eq. (\ref{nonreciprocal_dyson_family}), up to the physically irrelevant scalar contribution in Eq. (\ref{connection_uniqueness}). We conclude this section by noting that the enhanced QFI in Eq. (\ref{explicit_generalized_nonreciprocal_qfi}) does not constitute a metrological advantage at fixed signal strength, since increasing $|\kappa|$ increases the spectral width of the physical signal operator $\partial_\theta h_\kappa$ (see its definition in Sec. \ref{subsec_hermitian_comparison} below), given by $2\sqrt{(\partial_\theta E)^2+\kappa^2E^2}$ as follows from Eq. (\ref{nonreciprocal_h_derivative}), while leaving the spectrum and the metric unchanged.

\section{Fundamental bounds on precision}
\label{sec_precision_bounds}

We now examine general precision limits for quasi-Hermitian sensors and also compare with Hermitian reference sensors. For this we return to the standard sensing protocol of Secs. \ref{subsec_covariant_qfi} and \ref{subsec_hamiltonian_parameter_encoding}, in which the laboratory preparation $|\Psi_0\rangle$ and the laboratory POVM $\{\Pi_\mu\}$ are held fixed [Fig. \ref{fig3}(a)], independent of the unknown parameter $\theta$, i.e., $\partial_\theta|\Psi_0\rangle=0$ and $\partial_\theta\Pi_\mu=0$. Restricting ourselves to fixed laboratory POVMs excludes parameter-dependent readout contributions of the kind discussed in Sec. \ref{subsec_fixed_vs_moving_readouts} [cf. Eq. (\ref{prob_derivative_split}) and Fig. \ref{fig3}(b)], thereby ensuring that the precision limits we find isolate the information encoded purely in the evolved sensor state by the Hamiltonian dynamics and allow a fair comparison with Hermitian sensors to assess possible metrological advantage. 

\subsection{Bounds from the spectral response}
\label{subsec_spectral_precision_bounds}

At a fixed operating point and interrogation time, we first optimize the preparation and measurement for each laboratory realization. We then compare these optimized QFIs across all Dyson maps compatible with a given $H(\theta)$ and $\Theta(\theta)$, without imposing the additional constraints on the laboratory identification discussed in Sec. \ref{sec_operational_qfi}, since those constraints may restrict the attainable range. In other words, we impose no calibration conditions on the Dyson map. To this end, let $|n(\theta)\rangle$ denote the orthonormal eigenstates of the laboratory-frame Hermitian Hamiltonian $h(\theta)$, with eigenvalues $E_n(\theta)$. Differentiating the eigenvalue equation $h|n\rangle=E_n|n\rangle$ gives us
\begin{equation}
\langle m|\partial_\theta h|n\rangle
=
(\partial_\theta E_n)\delta_{mn}
+
(E_n-E_m)\langle m|\partial_\theta n\rangle,
\label{signal_generator_elements}
\end{equation}
and substituting Eq. (\ref{signal_generator_elements})
into the expression for the local generator in Eq. (\ref{local_generator}), we obtain \cite{Pang_2014}
\begin{equation}
\begin{aligned}
\langle n|G_\theta(t)|n\rangle
&=t\partial_\theta E_n,\\
\langle m|G_\theta(t)|n\rangle
&=i\left[e^{i(E_m-E_n)t}-1\right]
\langle m|\partial_\theta n\rangle,
\quad m\neq n.
\end{aligned}
\label{local_generator_matrix_elements}
\end{equation}
So while the diagonal elements of $G_\theta$ are determined entirely by the spectral response $\partial_\theta E_n$ of the sensor, its off-diagonal elements depend on how the physical energy eigenstates change relative to the fixed laboratory basis. By Eq. (\ref{local_generator_matrix_elements}), the expectation of $G_\theta$ in the energy state $|n\rangle$ is $t \partial_\theta E_n$. Since the largest of these expectations cannot exceed the largest eigenvalue of $G_\theta$ and the smallest cannot fall below its smallest eigenvalue, their difference cannot exceed the full eigenvalue width $\lambda_{\max}(G_\theta)-\lambda_{\min}(G_\theta)$, so Eq. (\ref{optimized_qfi}) directly gives
\begin{equation}
\mathcal{F}_{\mathrm{cov}}^{\max}(\theta,t)
\geq
t^2\left[
\max_n\partial_\theta E_n
-
\min_n\partial_\theta E_n
\right]^2.
\label{spectral_qfi_lower_bound}
\end{equation}
This lower bound in Eq. (\ref{spectral_qfi_lower_bound}) is consistent with the structure of the local generator in Hermitian metrology \cite{Pang_2014}. Importantly, this bound holds independently of the choice of metric and connection. Moreover, for any specified smooth metric of the form in Eq. (\ref{general_metric}), choosing smooth biorthogonal eigenvectors, one can construct a Dyson map
\begin{equation}
\Omega_{\mathrm{d}}(\theta)
=
\sum_n\sqrt{w_n(\theta)}
|e_n\rangle\langle\phi_n(\theta)|,
\label{diagonalizing_dyson_map}
\end{equation}
where $\{|e_n\rangle\}$ is a $\theta$-independent orthonormal laboratory basis. This map satisfies $\Omega_{\mathrm{d}}^\dagger\Omega_{\mathrm{d}}=\Theta$ and yields the laboratory Hamiltonian $h_{\mathrm{d}}(\theta)=\sum_n E_n(\theta)|e_n\rangle\langle e_n|$. The off-diagonal elements of the generator in Eq. (\ref{local_generator_matrix_elements}) then vanish and the equality is attained in Eq. (\ref{spectral_qfi_lower_bound}). For the assumed fixed-preparation and fixed-readout protocol, i.e., with $\partial_\theta|\Psi_0\rangle=0$, $\partial_\theta\Pi_\mu=0$, the spectral response thus determines the minimum optimized QFI over all laboratory realizations specified by smooth Dyson maps compatible with the given metric.

\vspace{2mm}

In contrast to the lower bound in Eq. (\ref{spectral_qfi_lower_bound}), the spectrum generally imposes no finite upper bound on the optimized QFI. We show this by considering another admissible Dyson map
$\Omega_{\mathrm{d},\zeta}(\theta)=e^{-i\zeta(\theta-\theta_0)B}\Omega_{\mathrm{d}}(\theta)$, where $B=|e_m\rangle\langle e_n|+|e_n\rangle\langle e_m|$ generates a rotation between two distinct laboratory energy eigenstates. At $\theta=\theta_0$, Eq. (\ref{local_generator_matrix_elements}) gives $|\langle m|G_\theta|n\rangle|=2|\zeta\sin[(E_m-E_n)t/2]|$. The full optimization includes probes supported on these two levels, so the eigenvalue gap of their $2\times2$ block is a lower bound on the spectral width of $G_\theta$. Thus, Eq. (\ref{optimized_qfi}) gives
\begin{equation}
\begin{aligned}
\mathcal{F}_{\mathrm{cov}}^{\max}(\theta_0,t)
\geq&
t^2(\partial_\theta E_m-\partial_\theta E_n)^2\\
&+16\zeta^2
\sin^2\left(\frac{(E_m-E_n)t}{2}\right),
\label{unbounded_realization_qfi}
\end{aligned}
\end{equation}
where all the spectral quantities are evaluated at $\theta_0$. Consequently, unless $(E_m-E_n)t$ is an integer multiple of $2\pi$ for every pair of energy levels, the optimized QFI can be made arbitrarily large without changing either the Hamiltonian or its metric. In other words, whenever $(E_m-E_n)t$ is not an integer multiple of $2\pi$ for at least one pair of levels, continuity of the QFI in $\zeta$ implies that every finite value above the lower bound in Eq. (\ref{spectral_qfi_lower_bound}) is attainable within the one-parameter family of Dyson maps $\Omega_{\mathrm{d},\zeta}$. For times when $(E_m-E_n)t$ is an integer multiple of $2\pi$ for every pair of energy levels, however, all the off-diagonal elements in Eq. (\ref{local_generator_matrix_elements}) vanish and the optimized QFI is uniquely determined by the spectral response. 

\vspace{2mm}

An important point deserves mention here. Because $h_{\mathrm{d}}(\theta)$ depends only on the eigenvalues $\{E_n(\theta)\}$, the set of compatible (unitarily equivalent) laboratory Hamiltonians $\{U(\theta)h_{\mathrm{d}}(\theta)U^\dagger(\theta)\}$, and hence the attainable range of optimized QFIs over unrestricted Dyson maps, is independent of the choice of smooth metric $\Theta(\theta)$. That is, the metric ambiguity affects the assigned precision once $\Omega(\theta)$ is constrained by a specific Dyson-map prescription (such as $\Omega=\Theta^{1/2}$) or when the quasi-Hermitian states and measurement operators are held fixed across metrics, as was considered in Sec. \ref{subsec_metrological_metric_ambiguity}.

\vspace{2mm}

We conclude this discussion with an observation regarding the long-time behavior for a fixed physical realization of the sensor. Eq. (\ref{local_generator_matrix_elements}) shows that the off-diagonal elements of $G_\theta$ remain bounded in time, whereas its diagonal elements grow linearly with $t$. Consequently, for any fixed smooth laboratory realization, the eigenvalues of $G_\theta(t)/t$ approach the values $\partial_\theta E_n$ at long times. Combining with Eq. (\ref{optimized_qfi}) gives the limit
\begin{equation}
\lim_{t\to\infty}
\frac{\mathcal{F}_{\mathrm{cov}}^{\max}(\theta,t)}{t^2}
=
\left[
\max_n\partial_\theta E_n
-
\min_n\partial_\theta E_n
\right]^2,
\label{universal_long_time_qfi}
\end{equation}
which holds for any fixed Dyson map, since it is determined solely by the spectral response $\partial_\theta E_n$. In particular, if all the energy levels have the same parameter derivative, the optimized QFI remains bounded in time.

\subsection{Comparison with Hermitian sensors}
\label{subsec_hermitian_comparison}

We now perform a comparison between quasi-Hermitian sensors and Hermitian ``reference'' sensors, in particular, at equal signal strength. For a small parameter change $\theta \mapsto \theta + \epsilon$, the Hamiltonian in the fixed laboratory frame can be expanded as
\begin{equation}
h(\theta+\epsilon)=h(\theta)+\epsilon \partial_\theta h(\theta)+O(\epsilon^2),
\end{equation}
showing that $\partial_\theta h(\theta)$ may be regarded as a signal operator. Let us differentiate the laboratory Hamiltonian in Eq. (\ref{hermitian_representation}) and using Eq. (\ref{metric_connection}), we obtain
\begin{equation}
\partial_\theta h(\theta)
=\Omega(\theta)\Bigl[
\partial_\theta H(\theta)+[\Gamma_\theta,H(\theta)]
\Bigr]\Omega^{-1}(\theta).
\label{physical_signal_generator}
\end{equation}
Thus, the physical response of the Hamiltonian to the unknown parameter is governed not just by $\partial_\theta H$, but by the combination $\partial_\theta H+[\Gamma_\theta,H]$, which is itself quasi-Hermitian with respect to $\Theta$ and therefore has a real spectrum, as follows from Eq. (\ref{physical_signal_generator}). In contrast, differentiating Eq. (\ref{quasi_hermiticity}) shows that
$\partial_\theta H$ is self-adjoint with respect to the metric $\Theta$ only when $(\partial_\theta\Theta)H=H^\dagger(\partial_\theta\Theta)$, a condition that can fail for a parameter-dependent metric. In other words, $\partial_\theta H$ is not generally a valid quasi-Hermitian observable, as opposed to $\partial_\theta H+[\Gamma_\theta,H]$. This shows the ``observable'' interpretation of the laboratory-frame signal operator $\partial_\theta h$, whose quasi-Hermitian representative is $\partial_\theta H(\theta)+[\Gamma_\theta,H(\theta)]$ and not the bare operator $\partial_\theta H$. 

\vspace{2mm}

To this end, let $\Delta(X)$ denote the difference between the largest and smallest eigenvalues of an operator $X$ with a real spectrum. For a fixed normalized state $|\Psi_0\rangle$ prepared in the laboratory frame, its energy expectation changes with $\theta$ at the rate $\langle\Psi_0|\partial_\theta h|\Psi_0\rangle$ and therefore $\Delta(\partial_\theta h)$ is the largest difference between these rates for two arbitrary prepared initial states. Eq. (\ref{local_generator}) shows how the effect of $\partial_\theta h$ builds up during the interrogation. At each instant, the integrand in Eq. (\ref{local_generator}) is a unitary transform of $\partial_\theta h$, so its expectation in any normalized state lies between the smallest and largest eigenvalues of $\partial_\theta h$. Integrating these bounds over time places every expectation value of $G_\theta$ between $t$ times those two eigenvalues, which gives $\Delta(G_\theta)\leq t\Delta(\partial_\theta h)$ \cite{Pang_2017}. Because by Eq. (\ref{optimized_qfi}) the optimized QFI is $\Delta(G_\theta)^2$, the width $\Delta(\partial_\theta h)$ sets its upper bound at fixed $t$. In the short-time limit, Eq. (\ref{local_generator}) gives
$G_\theta(t)/t\to\partial_\theta h$, so
Eq. (\ref{optimized_qfi}) gives
$\mathcal{F}_{\mathrm{cov}}^{\max}(\theta,t)/t^2\to\Delta^2(\partial_\theta h)$. The width is invariant under the Dyson-map phase freedom in Eq. (\ref{connection_uniqueness}), fixed unitary changes of laboratory basis, and scalar energy shifts $h(\theta)\mapsto h(\theta)+\alpha(\theta)I$, so we interpret this width as the ``physical'' signal strength when comparing sensors at equal interrogation time and operating point. Using Eqs. (\ref{optimized_qfi}) and
(\ref{physical_signal_generator}), we obtain
\begin{equation}
\mathcal{F}_{\mathrm{cov}}^{\max}(\theta,t)
\leq
t^2\Delta^2
\left(\partial_\theta H+[\Gamma_\theta,H]\right).
\label{physical_qfi_upper_bound}
\end{equation}
Unlike the lower bound in Eq. (\ref{spectral_qfi_lower_bound}), the upper bound in Eq. (\ref{physical_qfi_upper_bound})
generally depends on the physical connection. At an operating point $\theta=\theta_0$, let $v=\left.\partial_\theta h\right|_{\theta_0}$ be the laboratory signal operator, with $\partial_\theta h$ given by Eq. (\ref{physical_signal_generator}). For comparison, we also consider a Hermitian reference of the same dimension, with the Hamiltonian $h_{\mathrm{ref}}(\theta)=h_{\mathrm{ref},0}+(\theta-\theta_0)v$, where $[h_{\mathrm{ref},0},v]=0$. Eq. (\ref{local_generator}) then gives $G_{\mathrm{ref}}(t)=tv$, so Eqs. (\ref{optimized_qfi}) and (\ref{physical_qfi_upper_bound}) give
\begin{equation}
\mathcal{F}_{\mathrm{cov}}^{\max}(\theta_0,t)
\leq t^2\Delta^2(v)
=\mathcal{F}_{\mathrm{ref}}^{\max}(\theta_0,t).
\label{general_matched_signal_comparison}
\end{equation}
Thus, at equal interrogation time and local laboratory signal width $\Delta(v)$, an optimized Hermitian reference attains at least the local estimation precision of the quasi-Hermitian sensor when both the sensors allow optimization over parameter-independent laboratory preparations and fixed laboratory POVMs.

\vspace{2mm}

The comparison made above must be discussed in the context of the enhanced QFI in Eq. (\ref{additive_sensor_qfi}) at $\kappa=0$ \cite{Arkhipov_2026} for the additive two-level sensor $H_{\mathrm{add}}(\theta)$ of the form in Eq. (\ref{nonreciprocal_sensor}) with $\delta\neq 1$. In this case, we recall that the Hermitian representative is $h_0$ from Eq. (\ref{rotating_physical_hamiltonian}), with the response $\partial_\theta h_0$ from Eq. (\ref{nonreciprocal_h_derivative}). The physical signal operator [Eq. (\ref{physical_signal_generator})] $\partial_\theta h_0 = \Omega_0(\partial_\theta H_{\mathrm{add}}+[\Gamma_\theta^{(0)},H_{\mathrm{add}}])\Omega_0^{-1}$, with the Dyson map corresponding to Eq. (\ref{nonreciprocal_dyson_family}) with $\kappa=0$, acquires a diverging spectral width near the EP due to the connection term (see Appendix \ref{app:arkhipov_comparison} for the explicit calculation). Indeed, at $\kappa=0$ and the operating point $\theta=\theta_0$, setting $v=\left.\partial_\theta h_0\right|_{\theta_0}$ and comparing Eqs. (\ref{additive_sensor_qfi}) and (\ref{app_signal_width}) shows that Eq. (\ref{general_matched_signal_comparison}) is saturated with $\mathcal{F}_{\mathrm{cov,add}}^{\max}(\theta_0,t)=t^2\Delta^2(v)=\mathcal{F}_{\mathrm{ref}}^{\max}(\theta_0,t)$ at every operating point in the quasi-Hermitian interval and at every interrogation time. Thus, a Hermitian reference matched separately at each $\theta_0$ reproduces the divergent QFI as $\theta_0\to-\min(\delta,\delta^{-1})$, while the Hermitian family $h_0(\theta)=E(\theta)\sigma_x$ in Eq. (\ref{rotating_physical_hamiltonian}) attains that QFI throughout the interval. Although the bare matrix derivative $\partial_\theta H_{\mathrm{add}}=\sigma_x$ remains bounded, it is not a valid quasi-Hermitian observable under $\Theta_{\mathrm{add}}(\theta)$ for $\delta\neq 1$, while the Dyson map $\Omega_0(\theta_0)$ becomes ill-conditioned, with either $\Omega_0$ or $\Omega_0^{-1}$ approaching a singular matrix, as $\theta_0\to-\min(\delta,\delta^{-1})$. From the quasi-Hermitian perspective, the divergence therefore reflects a genuinely unbounded local physical signal strength in the laboratory frame rather than a fundamental advantage over a Hermitian reference. 

\vspace{2mm}

Our comparison differs in physical setting from the no-advantage analysis of \cite{Ding_2023}, where non-Hermitian sensors realized through enlarged Hermitian systems were considered, as opposed to our result in Eq. (\ref{general_matched_signal_comparison})
which applies directly by comparing quasi-Hermitian sensors with a Hermitian reference in the same Hilbert-space dimension. However, whether a quasi-Hermitian sensor can offer an advantage under additional experimental constraints remains an open question.

\section{Conclusions}
\label{sec_conclusions}

In this work, we have shown that the ultimate estimation precision of a quasi-Hermitian quantum sensor is not generally determined by its Hamiltonian or even by the specification of its physical inner-product metric. Additional physical information is required to determine how the unknown parameter is encoded relative to the laboratory preparation and measurement operations. We have shown how observables with independently known operator representations can provide this information and demonstrated its metrological significance using nonreciprocal two-level sensors.

\vspace{2mm}

Despite this ambiguity, the spectral response determines a lower bound on the optimized QFI over laboratory realizations and sets the coefficient of its $t^2$ growth at long times for each fixed realization. These precision limits are in agreement with the results of Hermitian Hamiltonian parameter estimation \cite{Pang_2014}, showing that quasi-Hermiticity does not automatically give rise to an intrinsic advantage. Our analysis further shows that quasi-Hermitian sensors cannot outperform an optimal Hermitian reference at equal interrogation time and local physical signal strength, assuming we can choose any parameter-independent laboratory preparation and any fixed laboratory POVM. Our results therefore provide a framework for assessing metrological advantages in quasi-Hermitian systems and show why identifying the operators for laboratory measurements is crucial when designing and characterizing non-Hermitian quantum sensors.\\

\textbf{Acknowledgements:} The author thanks the organizers and participants of the meeting {\it Pseudo-Hermitian Hamiltonians and Quantum Physics (PHHQP23)} in Erice, where this work was conceptualized. In particular, the author has benefited from the inspiring talks by Bhabani Mandal and Ievgen Arkhipov. Stimulating discussions with Miloslav Znojil, Bhabani Mandal, Akash Sinha, Bijan Bagchi, Ranjan Modak, and Maxine McCarthy are gratefully acknowledged. The author thanks Miloslav Znojil and Akash Sinha for reading an earlier version of the manuscript. The author used GPT-6 Sol (OpenAI) for language edits and for checking and adapting the analytical derivations. All the prompts were directed by the author, and all the results were independently verified by the author, who takes full responsibility for the content of this paper.

\appendix
\section{Physical signal strength for the additive two-level sensor}
\label{app:arkhipov_comparison}

In this Appendix, we explicitly evaluate the physical signal operator in Eq. (\ref{physical_signal_generator}) for the additive nonreciprocal Hamiltonian $H_{\mathrm{add}}(\theta)$ of the form in Eq. (\ref{nonreciprocal_sensor}) with $a(\theta)=\delta^{-1}+\theta$, $b(\theta)=\delta+\theta$, $\delta\neq 1$, and $\kappa=0$. For the diagonal Dyson map $\Omega_0=\mathrm{diag}(1,q)$ [Eq. (\ref{nonreciprocal_dyson_family})] with $q=\sqrt{a/b}$ obtained from Eq. (\ref{nonreciprocal_dyson_family}) at $\kappa=0$, the parameter-space connection in Eq. (\ref{nonreciprocal_connection_family}) reduces to $\Gamma_\theta^{(0)}=\mathrm{diag}(0,\partial_\theta q/q)$, where $\partial_\theta q/q=(b-a)/(2ab)$. Evaluating the quasi-Hermitian signal operator in Eq. (\ref{physical_signal_generator}) gives
\begin{equation}
\partial_\theta H_{\mathrm{add}} + [\Gamma_\theta^{(0)}, H_{\mathrm{add}}]
= \frac{a+b}{2}
\begin{pmatrix}
0 & b^{-1}\\
a^{-1} & 0
\end{pmatrix}.
\label{app_quasi_hermitian_signal}
\end{equation}
Now mapping Eq. (\ref{app_quasi_hermitian_signal}) to the laboratory frame via $\Omega_0$ yields the Hermitian physical signal operator $\partial_\theta h_0 = (\partial_\theta E)\sigma_x$ from Eq. (\ref{nonreciprocal_h_derivative}), associated with $h_0(\theta)=E(\theta)\sigma_x$ in Eq. (\ref{rotating_physical_hamiltonian}). The eigenvalue width of $\partial_\theta h_0$ is
\begin{equation}
\Delta(\partial_\theta h_0)
= \frac{a+b}{\sqrt{ab}}
= \frac{\delta^2+2\theta\delta+1}{\sqrt{\delta(\delta+\theta)(1+\delta\theta)}}.
\label{app_signal_width}
\end{equation}
At the operating point $\theta =\theta_0$ used in Sec. \ref{subsec_hermitian_comparison}, we set $v=\left.\partial_\theta h_0\right|_{\theta=\theta_0}$, so
$\Delta(v)=\left.\Delta(\partial_\theta h_0)\right|_{\theta=\theta_0}$. As $\theta_0\to-\min(\delta,\delta^{-1})$ from within the quasi-Hermitian interval, either $a(\theta_0)\to0$ or $b(\theta_0)\to0$. Consequently, the connection term
$[\Gamma_\theta^{(0)},H_{\mathrm{add}}(\theta)]$ evaluated at $\theta_0$ diverges, as does $\Delta(v)$. At $\kappa=0$, Eq. (\ref{additive_sensor_qfi}) gives the QFI
$\mathcal{F}_{\mathrm{cov,add}}^{\max}(\theta_0,t)=t^2\Delta^2(v)$, which grows without bound as $\theta_0\to-\min(\delta,\delta^{-1})$ from within the quasi-Hermitian regime, with the divergence accounted for by the growth of the local physical signal strength $\Delta(v)$.


\begin{thebibliography}{99}

\bibitem{Wiersig_2014}
J. Wiersig, {\it Enhancing the sensitivity of frequency and energy splitting detection by using exceptional points: Application to microcavity sensors for single-particle detection}, Phys. Rev. Lett. \textbf{112}, 203901 (2014).

\bibitem{Chen_2017}
W. Chen, \c{S}. K. \"Ozdemir, G. Zhao, J. Wiersig, and L. Yang, {\it Exceptional points enhance sensing in an optical microcavity}, Nature \textbf{548}, 192 (2017).

\bibitem{Hodaei_2017}
H. Hodaei, A. U. Hassan, S. Wittek, H. Garcia-Gracia, R. El-Ganainy, D. N. Christodoulides, and M. Khajavikhan, {\it Enhanced sensitivity at higher-order exceptional points}, Nature \textbf{548}, 187 (2017).

\bibitem{Berry_2004}
M. V. Berry, {\it Physics of nonhermitian degeneracies}, Czech. J. Phys. \textbf{54}, 1039 (2004). 

\bibitem{Heiss_2012}
W. D. Heiss, {\it The physics of exceptional points}, J. Phys. A: Math. Theor. \textbf{45}, 444016 (2012).

\bibitem{Ashida_2020}
Y. Ashida, Z. Gong, and M. Ueda, {\it Non-Hermitian physics}, Adv. Phys. \textbf{69}, 249 (2020).

\bibitem{Langbein_2018}
W. Langbein, {\it No exceptional precision of exceptional-point sensors}, Phys. Rev. A \textbf{98}, 023805 (2018).

\bibitem{Lau_2018}
H.-K. Lau and A. A. Clerk, {\it Fundamental limits and non-reciprocal approaches in non-Hermitian quantum sensing}, Nat. Commun. \textbf{9}, 4320 (2018).

\bibitem{Zhang_2019}
M. Zhang, W. Sweeney, C. W. Hsu, L. Yang, A. D. Stone, and L. Jiang, {\it Quantum noise theory of exceptional point amplifying sensors}, Phys. Rev. Lett. \textbf{123}, 180501 (2019).

\bibitem{Bao_2021}
L. Bao, B. Qi, D. Dong, and F. Nori, {\it Fundamental limits for reciprocal and nonreciprocal non-Hermitian quantum sensing}, Phys. Rev. A \textbf{103}, 042418 (2021).

\bibitem{Ding_2023}
W. Ding, X. Wang, and S. Chen, {\it Fundamental sensitivity limits for non-Hermitian quantum sensors}, Phys. Rev. Lett. \textbf{131}, 160801 (2023).

\bibitem{Braunstein_1994}
S. L. Braunstein and C. M. Caves, {\it Statistical distance and the geometry of quantum states}, Phys. Rev. Lett. \textbf{72}, 3439 (1994).

\bibitem{Paris_2009}
M. G. A. Paris, {\it Quantum estimation for quantum technology}, Int. J. Quantum Inf. \textbf{7}, 125 (2009).

\bibitem{Giovannetti_2011}
V. Giovannetti, S. Lloyd, and L. Maccone, {\it Advances in quantum metrology}, Nat. Photonics \textbf{5}, 222 (2011).

\bibitem{Wiersig_2026}
J. Wiersig and S. Rotter,
{\it Fundamental limits of non-Hermitian sensing from quantum Fisher information},
Rep. Prog. Phys. \textbf{89}, 067501 (2026).

\bibitem{Ghosh_2026}
A. Ghosh and M. Bhattacharya, {\it Optimal quantum discrimination at Liouvillian exceptional points}, arXiv:2610.37660.

\bibitem{McDonald_2020}
A. McDonald and A. A. Clerk, {\it Exponentially-enhanced quantum sensing with non-Hermitian lattice dynamics}, Nat. Commun. \textbf{11}, 5382 (2020).

\bibitem{Budich_2020}
J. C. Budich and E. J. Bergholtz, {\it Non-Hermitian topological sensors}, Phys. Rev. Lett. \textbf{125}, 180403 (2020). 

\bibitem{Ehrhardt_2024}
C. Ehrhardt and J. Larson, {\it Exploring the impact of fluctuation-induced criticality on non-Hermitian skin effect and quantum sensors}, Phys. Rev. Research \textbf{6}, 023135 (2024).

\bibitem{Chu_2020}
Y. Chu, Y. Liu, H. Liu, and J. Cai, {\it Quantum sensing with a single-qubit pseudo-Hermitian system}, Phys. Rev. Lett. \textbf{124}, 020501 (2020).

\bibitem{Yu_2020}
S. Yu, Y. Meng, J.-S. Tang, X.-Y. Xu, Y.-T. Wang, P. Yin, Z.-J. Ke, W. Liu, Z.-P. Li, Y.-Z. Yang, G. Chen, Y.-J. Han, C.-F. Li, and G.-C. Guo, {\it Experimental investigation of quantum $\mathcal{PT}$-enhanced sensor}, Phys. Rev. Lett. \textbf{125}, 240506 (2020).

\bibitem{Yu_2023}
X. Yu and C. Zhang, {\it Quantum parameter estimation of non-Hermitian systems with optimal measurements}, Phys. Rev. A \textbf{108}, 022215 (2023).

\bibitem{Arkhipov_2026}
I. I. Arkhipov, F. Nori, and \c{S}. K. \"Ozdemir, {\it Achieving the quantum Fisher information bound in pseudo-Hermitian sensors}, Phys. Rev. Lett. \textbf{136}, 080802 (2026).

\bibitem{Naikoo_2026}
J. Naikoo, R. W. Chhajlany, J. Ko{\l}ody\'nski, and A. Miranowicz, {\it Precision assessment in non-Hermitian systems: A comparative study of three formalisms}, New J. Phys. \textbf{28}, 034508 (2026).

\bibitem{Scholtz_1992}
F. G. Scholtz, H. B. Geyer, and F. J. W. Hahne, {\it Quasi-Hermitian operators in quantum mechanics and the variational principle}, Ann. Phys. (N.Y.) \textbf{213}, 74 (1992).

\bibitem{Bender_2002}
C. M. Bender, D. C. Brody, and H. F. Jones, {\it Complex extension of quantum mechanics}, Phys. Rev. Lett. \textbf{89}, 270401 (2002); Erratum: Phys. Rev. Lett. \textbf{92}, 119902 (2004). 

\bibitem{Mostafazadeh_2002}
A. Mostafazadeh, {\it Pseudo-Hermiticity versus $\mathcal{PT}$-symmetry II: A complete characterization of non-Hermitian Hamiltonians with a real spectrum}, J. Math. Phys. \textbf{43}, 2814 (2002).

\bibitem{Mostafazadeh_2010}
A. Mostafazadeh, {\it Pseudo-Hermitian representation of quantum mechanics}, Int. J. Geom. Methods Mod. Phys. \textbf{7}, 1191 (2010).

\bibitem{Bagarello_2015}
F. Bagarello, J.-P. Gazeau, F. H. Szafraniec, and M. Znojil (Eds.), {\it Non-selfadjoint operators in quantum physics: Mathematical aspects}, Wiley (2015).

\bibitem{Krejcirik_2015}
D. Krej\v{c}i\v{r}\'{\i}k, P. Siegl, M. Tater, and J. Viola, {\it Pseudospectra in non-Hermitian quantum mechanics}, J. Math. Phys. \textbf{56}, 103513 (2015).

\bibitem{Ju_2019}
C.-Y. Ju, A. Miranowicz, G.-Y. Chen, and F. Nori, {\it Non-Hermitian Hamiltonians and no-go theorems in quantum information}, Phys. Rev. A \textbf{100}, 062118 (2019).

\bibitem{Mostafazadeh_2006}
A. Mostafazadeh and S. \"Oz\c{c}elik,
{\it Explicit realization of pseudo-Hermitian and quasi-Hermitian quantum mechanics for two-level systems}, Turk. J. Phys. \textbf{30}, 437 (2006).

\bibitem{Musumbu_2007}
D. P. Musumbu, H. B. Geyer, and W. D. Heiss, {\it Choice of a metric for the non-Hermitian oscillator}, J. Phys. A: Math. Theor. \textbf{40}, F75 (2007).

\bibitem{Mostafazadeh_2008}
A. Mostafazadeh, {\it Metric operators for quasi-Hermitian Hamiltonians and symmetries of equivalent Hermitian Hamiltonians}, J. Phys. A: Math. Theor. \textbf{41}, 244017 (2008).

\bibitem{Geyer_2008}
H. B. Geyer, W. D. Heiss, and F. G. Scholtz, {\it The physical interpretation of non-Hermitian Hamiltonians and other observables}, Can. J. Phys. \textbf{86}, 1195 (2008).

\bibitem{Znojil_2025}
M. Znojil, {\it Mutual compatibility/incompatibility of quasi-Hermitian quantum observables},
Symmetry \textbf{17}, 708 (2025).

\bibitem{Mostafazadeh_2018}
A. Mostafazadeh, {\it Energy observable for a quantum system with a dynamical Hilbert space and a global geometric extension of quantum theory}, Phys. Rev. D \textbf{98}, 046022 (2018).

\bibitem{Ju_2024}
C.-Y. Ju, A. Miranowicz, Y.-N. Chen, G.-Y. Chen, and F. Nori, {\it Emergent parallel transport and curvature in Hermitian and non-Hermitian quantum mechanics}, Quantum \textbf{8}, 1277 (2024).

\bibitem{Arkhipov_2026a}
I. I. Arkhipov, {\it Covariant formulation of the Berry connection in non-Hermitian systems}, Phys. Rev. Research \textbf{8}, 033037 (2026).

\bibitem{Das_2026}
G. Das, S. Shekhar, and B. P. Mandal,
{\it A gauge-covariant geometric framework for non-Hermitian quantum systems}, arXiv:2606.15922.

\bibitem{Wang_2026}
M.-Z. Wang, X.-Y. Hou, and H. Guo, {\it Quantum geometric tensor in parameter-dependent quasi-Hermitian systems}, arXiv:2611.29314.

\bibitem{Ghosh_2026a}
A. Ghosh, A. Miranowicz, and M. Znojil, {\it Twin Hamiltonians, alternative parametrizations of the Dyson maps, and the probabilistic interpretation problem in quasi-Hermitian quantum mechanics}, Symmetry \textbf{18}, 189 (2026). 

\bibitem{Pang_2014}
S. Pang and T. A. Brun, {\it Quantum metrology for a general Hamiltonian parameter}, Phys. Rev. A \textbf{90}, 022117 (2014); Erratum: Phys. Rev. A \textbf{93}, 059901(E) (2016).

\bibitem{Brody_2014}
D. C. Brody, {\it Biorthogonal quantum mechanics}, J. Phys. A: Math. Theor. \textbf{47}, 035305 (2014).

\bibitem{Seveso_2017}
L. Seveso, M. A. C. Rossi, and M. G. A. Paris, {\it Quantum metrology beyond the quantum Cram\'er-Rao theorem}, Phys. Rev. A \textbf{95}, 012111 (2017).

\bibitem{Pang_2017}
S. Pang and A. N. Jordan, {\it Optimal adaptive control for quantum metrology with time-dependent Hamiltonians}, Nat. Commun. \textbf{8}, 14695 (2017).

\end{thebibliography}
\end{document}